\documentclass[10pt,aps,prapplied,twocolumn,superscriptaddress,longbibliography]{revtex4-2}
\usepackage[T1]{fontenc}
\usepackage[utf8]{inputenc}
\usepackage{lmodern}
\usepackage{amsmath,amssymb,bm}
\usepackage{graphicx}
\usepackage{xcolor}
\usepackage{booktabs}
\usepackage{hyperref}   
\definecolor{lightblue}{rgb}{0.25,0.55,0.85}
\hypersetup{
    colorlinks=true,
    linkcolor=lightblue,
    citecolor=lightblue,
    urlcolor=lightblue
}

\hypersetup{pdfcreator={LaTeX}, pdfproducer={pdfTeX}}
\ifdefined\pdfsuppressptexinfo\pdfsuppressptexinfo=-1\fi

\newcommand{\SM}{Supplemental Material~\cite{supp}}

\begin{document}
\title{Nanoscale gradient imaging of a magnetic tip with a single spin in diamond}
\author{Raul Gonzalez Brouwer}
\thanks{Contact author: raul.gonzalez-brouwer@uni-ulm.de}
\affiliation{Institute for Quantum Optics, Ulm University, Albert-Einstein-Allee 11, 89081 Ulm, Germany}
\author{Ainitze Biteri Uribarren}
\affiliation{Department of Physical Chemistry, University of the Basque Country UPV/EHU, Apartado 644, 48080 Bilbao, Spain}
\affiliation{EHU Quantum Center, University of the Basque Country UPV/EHU, Leioa, Spain}
\author{Berndt Koslowski}
\affiliation{Institute for Quantum Optics, Ulm University, Albert-Einstein-Allee 11, 89081 Ulm, Germany}
\author{Jorge Casanova}
\affiliation{Department of Physical Chemistry, University of the Basque Country UPV/EHU, Apartado 644, 48080 Bilbao, Spain}
\affiliation{EHU Quantum Center, University of the Basque Country UPV/EHU, Leioa, Spain}
\author{Fedor Jelezko}
\affiliation{Institute for Quantum Optics, Ulm University, Albert-Einstein-Allee 11, 89081 Ulm, Germany}
\affiliation{Center for Integrated Quantum Science and Technology (IQST), 89081 Ulm, Germany}
\date{\today}

\begin{abstract}
Magnetic force microscopy (MFM) is widely used to image nanoscale magnetic structures such as skyrmions, domain walls, and two-dimensional magnetic textures. The magnetization of the samples is mapped indirectly through the force on a tip whose field is rarely known. Here, we use a shallow single nitrogen-vacancy (NV) center in diamond to map the stray field and field gradient of an MFM tip by using pulsed optically detected magnetic resonance at different microwave frequencies; each scan traces a single field contour whose value is set by the microwave frequency and the NV spin constants. The spacing between neighboring contours yields the field gradient. With 1~nm pixels, we map fields up to 16~mT and measure gradients up to 0.2~mT~nm$^{-1}$, comparable to those of custom-made tips for nanoscale magnetic resonance imaging (MRI). A model of a cobalt alloy coating reproduces all measured contours with a root-mean-square field deviation of 0.34~mT and indicates that the magnetization is confined to approximately the first micrometer from the tip apex. Such a calibrated MFM tip could supply the bias field and the spatial encoding gradient for nanoscale MRI and, more broadly, precisely positioned gradients could support a range of experiments in nanoscale spectroscopy, quantum sensing, and spin control.
\end{abstract}

\maketitle

\section{Introduction}
Images of nanoscale magnetic structures, such as domains, domain walls, vortices and skyrmions, are commonly obtained by magnetic force microscopy (MFM)~\cite{kazakova2019frontiers}. A magnetized tip on a cantilever is scanned over the sample at a fixed height, and the gradient of the force from the sample's stray field changes the resonance frequency of the cantilever. In general, the MFM signal cannot be converted into a value of the sample magnetization, since the properties of the tip are unknown~\cite{haberle2012}. The usual approach to quantitative MFM is thus to measure the response to a known reference sample and to represent the tip by a few parameters determined in this way~\cite{vanschendel2000method}. The tip parameters, however, remain tied to the reference sample.

The tip field also matters for nanoscale magnetic resonance. Nitrogen-vacancy (NV) centers a few nm below the surface of a diamond can observe nuclear magnetic resonance (NMR) from a sample volume of order $d^3$, set by the depth $d$ of the NV~\cite{staudacherNuclearMagneticResonance2013,maminNanoscaleNuclearMagnetic2013}. In a large enough field gradient, different positions give different NMR frequencies, which is the basis of magnetic resonance imaging (MRI)~\cite{degen2009,grinoldsSubnanometreResolutionThreedimensional2014}. The field of a magnetized tip can provide such a gradient close to the sample. For MRI as for MFM, what matters is the field within about 100~nm of the apex. This is also where the field is hardest to measure, because it is strongest there and changes fastest.

NV centers image magnetic fields by optically detected magnetic resonance (ODMR), both in widefield microscopes and as scanning single-spin probes~\cite{casolaProbingCondensedMatter2018}. A single NV center can measure the field of a tip in real space~\cite{rondinMagnetometryNitrogenvacancyDefects2014}. If a tip is scanned over the NV with a fixed microwave (MW) frequency applied, the image is dark at all positions where the NV is resonant with the MW frequency. The image therefore shows a contour of constant field along the NV axis~\cite{balasubramanianNanoscaleImagingMagnetometry2008}. Sakar \textit{et al.}~\cite{sakarQuantumCalibratedMagnetic2021} mapped the field of a commercial tip by measuring the full NV resonance on a 100~nm square grid, with the NV about 84~nm below the tip apex, but considered this too time-consuming to be generally practical.

Here we map the field around the tip by imaging its contour lines with spatially resolved ODMR. Each scanned image (frame) is recorded with a $\pi$ pulse at one MW frequency and shows a single contour. The field of this contour is calculated from the MW frequency, the zero-field splitting $D$ and the gyromagnetic ratio $\gamma_e$. The field scale is therefore set by a frequency and by constants of the NV center, not by a reference sample. Successive frames are taken in steps of 1.02~mT, so the field gradient can be calculated directly, without any applied field and without having to identify which field each contour corresponds to. We find fields up to 16~mT and gradients of 0.2~mT\,nm$^{-1}$ close to the apex, comparable to those of tips fabricated for nanoscale MRI~\cite{grinoldsSubnanometreResolutionThreedimensional2014}.

The contours, however, give only the field component along the NV axis, so they depend on the angle between the tip field and this axis. Close to the apex, this angle changes strongly: the field is almost parallel to the NV axis on one side of the frame and at up to $70^\circ$ to it on the other. To measure the transverse component, we drive both NV transitions at once. The contours then split where the transverse component is large, and the splitting measures it. From the ring pairs we also estimate the tilt of the tip axis, about $28^\circ$ from the surface normal, and with this tilt we model the magnetization of the coating. Fitted to six frames at fields up to 3~mT, the model predicts all 31 contours up to 16~mT, including the 26 outside the fit, to within 0.34~mT rms. It also reproduces the measured field gradient and transverse field (Sec.~\ref{sec:model}).

This calibration is useful in three ways. For MFM, the effective length of the magnetized region is of order 1~$\mu$m, an order of magnitude shorter than the full 12~$\mu$m coating assumed in the pseudo-pole approximation~\cite{haberle2012}. For metrology, the contours calibrate the field of the tip itself near its apex, without a reference sample. Their values follow from a frequency, which can be referenced to the SI second, and from constants of the NV center; only the lateral scale relies on the calibration of the scanner. For nanoscale MRI, the calibrated tip provides a known applied field, including its transverse component, and a gradient that can encode proton positions on the nanometer scale (Sec.~\ref{sec:conclusion}). The model is tested from 30 to 300~nm from the field maximum.

\section{Principle and experiment}\label{sec:principle}
\begin{figure}[t]
    \centering
    \includegraphics[width=\columnwidth]{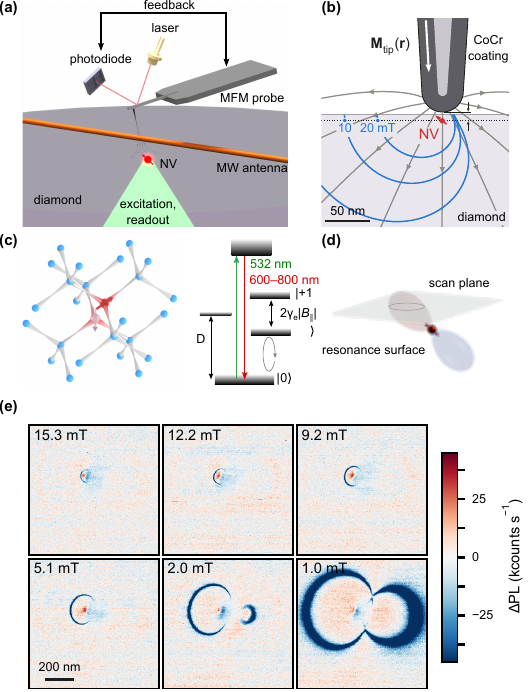}
    \caption{Principle. (a)~A magnetic tip is scanned in tapping mode above a shallow NV center in a diamond solid immersion lens; the NV is excited and read out from below, and a copper wire delivers the MW field. (b)~Side view of the apex in the vertical plane of the NV axis, from the tip model of Sec.~\ref{sec:model}: magnetic coating (dark; arrow: magnetization $\mathbf{M}_\mathrm{tip}(\mathbf{r})$), field lines (gray), NV (red; arrow: NV axis) 34~nm below the apex (fitted effective distance of the tapping tip), and lines of constant $|B_\parallel|$ (blue). Scanning moves the NV along the dotted line; each crossing with a blue line is one ring in (e), and the distance between crossings gives the gradient. (c)~NV center and its spin levels: the tip field splits $m_s=\pm1$ by $2\gamma_e|B_\parallel|$, and a MW $\pi$ pulse at $f$ transfers the bright $m_s=0$ state to a darker $m_s=\pm1$ state where $|B_\parallel| = |f-D|/\gamma_e$. (d)~The tip positions at which the NV is resonant form a surface; the scan plane cuts it in a ring. (e)~Six of the 42 ODMR frames, background subtracted; $|B_\parallel|$ of the contour in each panel ($f<D$ except at 1.0~mT). Color: $\Delta$PL, the change of the photoluminescence (PL) from its MW-independent background (mean count rate 484~kcounts/s); dark: NV on resonance. Scale bar: 200~nm.}
    \label{fig:frames}
\end{figure}

The NV ground-state spin has the zero-field splitting $D \approx 2.87$~GHz between $m_s=0$ and $m_s=\pm1$ (Fig.~\ref{fig:frames}(c)). The field component $B_\parallel$ along the NV axis shifts the two transitions to $f_\pm = D \pm \gamma_e |B_\parallel|$, with $\gamma_e = 28$~GHz\,T$^{-1}$. The transverse component $B_\perp$ shifts them only in second order~\cite{barrySensitivityOptimizationNVdiamond2020} (Sec.~\ref{sec:doubledrive}). At a fixed MW frequency $f$, the NV is therefore dark after a $\pi$ pulse wherever the tip places it on the contour
\begin{equation}
    |B_\parallel(x,y)| = |f-D|/\gamma_e ,
    \label{eq:contour}
\end{equation}
with $(x,y)$ the position of the tip relative to the NV. The tip positions on resonance form a surface around the NV, and the scan plane cuts it in a ring (Fig.~\ref{fig:frames}(d)). Frames $\Delta f$ apart trace contours $\Delta f/\gamma_e$ apart, and the lateral gradient is $G = (\Delta f/\gamma_e)/s$, with $s$ the spacing of neighboring contours (Fig.~\ref{fig:frames}(b)). The contour values need no calibration of the tip, the scan height or the optical detection.

The NV center lies 6--8~nm below the surface of a diamond solid immersion lens (Fig.~\ref{fig:frames}(a); Appendix~\ref{app:methods}). A commercial MFM tip (Team Nanotec HR-MFM, Co-alloy coating) is scanned above it in tapping mode, while a $\pi$ pulse (83~ns) and a 3~$\mu$s laser pulse repeat continuously (pulsed ODMR). The photons are assigned to the pixels with the line clock of the atomic force microscope (AFM). We recorded 42 frames from 2300 to 3468.5~MHz in steps of $\Delta f = 28.5$~MHz, i.e., contours 1.02~mT apart. Each frame covers $1\times1~\mu\mathrm{m}^2$ with $1024\times1024$ pixels (0.98~nm).

Each frame shows a resonance ring (Fig.~\ref{fig:frames}(e)) that reduces as $|f-D|$ grows. At its center, where the tip is above the NV, the fluorescence is quenched, as observed before with a CoCr-coated MFM tip~\cite{sakarQuantumCalibratedMagnetic2021}. The metal coating quenches the emission optically, through non-radiative energy transfer into the metal~\cite{chanceMolecularFluorescenceEnergy1978,angerEnhancementQuenchingSingleMolecule2006}, as imaged with single NV centers scanned near metal structures~\cite{schellScanningSingleQuantum2014,beamsNanoscaleFluorescenceLifetime2013}. When the field of the tip has a large component perpendicular to the NV axis, it also quenches the emission magnetically, by mixing the spin states~\cite{tetienneMagneticfielddependentPhotodynamicsSingle2012}. Neither effect depends on the MW driving frequency, so both are removed by subtracting the mean of all frames, smoothed with a 10-nm Gaussian so that it does not contain the rings. The area with the strongest quenching is excluded from the analysis (Appendix~\ref{app:methods}). The outer rings are $\approx 10$~nm wide and 13\% deep; the width is as expected for the $\pi$ pulse at a Rabi frequency of 6~MHz. With 431 photons per pixel, a ring resolves $\delta B \approx 132~\mu$T per pixel at the shot-noise limit (\SM, Sec.~VII).

\section{Field and gradient of the tip}\label{sec:gradient}
\begin{figure*}[t]
    \centering
    \includegraphics[width=\textwidth]{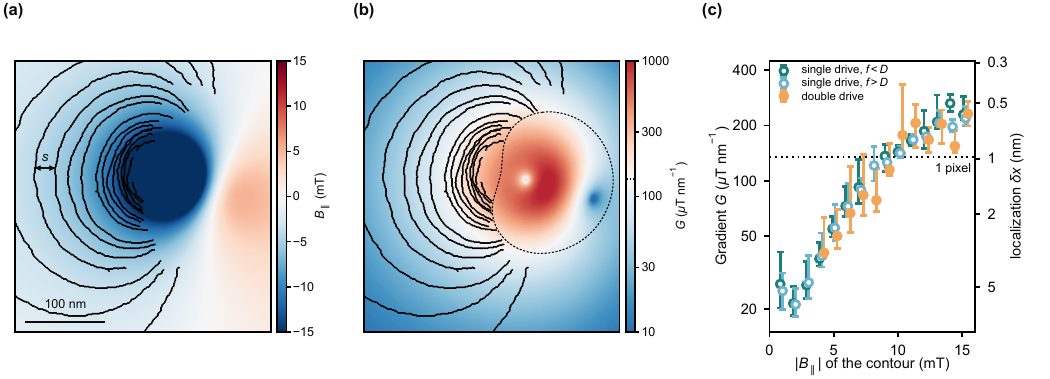}
    \caption{Measured field and gradient of the tip. (a)~Measured ring center lines of the single-drive run ($f<D$, black), one frame per contour, versus the tip position, on $B_\parallel$ of the calibrated tip model (color, Sec.~\ref{sec:model}); $s$: spacing of two neighboring contours. (b)~The same lines on the lateral gradient $G$ of the model; white: $G = 135~\mu\mathrm{T\,nm^{-1}}$, one pixel in (c); $G = 0$ at the field extrema. All gradients above $0.5~\mathrm{mT\,nm^{-1}}$ lie where the fluorescence is quenched by more than 30\% (dashed), which hides the rings there. (c)~Local lateral gradient $G = 1.02~\mathrm{mT}/s$ versus $|B_\parallel|$ (median and interquartile range per contour) for three independent ring sets: the two transitions of the single-drive run and the double-drive run. Right axis: localization $\delta x = \delta B/G$ for $\delta B = 132~\mu$T per pixel. Details: \SM, Sec.~VII.}
    \label{fig:gradient}
\end{figure*}

The center line of each ring is assigned the value of Eq.~\eqref{eq:contour}, and the gradient at each point follows from the distance to the neighboring contour lines of the same transition (Fig.~\ref{fig:gradient}(a)). The contours close around the field maximum up to $|B_\parallel| \approx 16$~mT. The gradient rises from $24~\mu\mathrm{T\,nm^{-1}}$ on the 1--4~mT contours to 130--150~$\mu\mathrm{T\,nm^{-1}}$ at 8--12~mT and $\approx 0.2~\mathrm{mT\,nm^{-1}}$ at 12--16~mT, within $\approx100$~nm of the field maximum (Fig.~\ref{fig:gradient}(c)). Three independent sets of rings agree within 13\% (\SM, Table~S6): the two transitions of one run and a second run with the double drive (Sec.~\ref{sec:doubledrive}). With $\delta B \approx 132~\mu$T per pixel, these gradients locate the tip relative to the NV to 3--6~nm in the outer contours and to about 1~nm above 9~mT (Fig.~\ref{fig:gradient}(c), right axis). The tip drifted by up to 20~nm during the run; the drift is measured from the MW-independent fluorescence and corrected (\SM, Sec.~VII).

\section{Transverse field from the double drive}\label{sec:doubledrive}
\begin{figure*}[t]
    \centering
    \includegraphics[width=\textwidth]{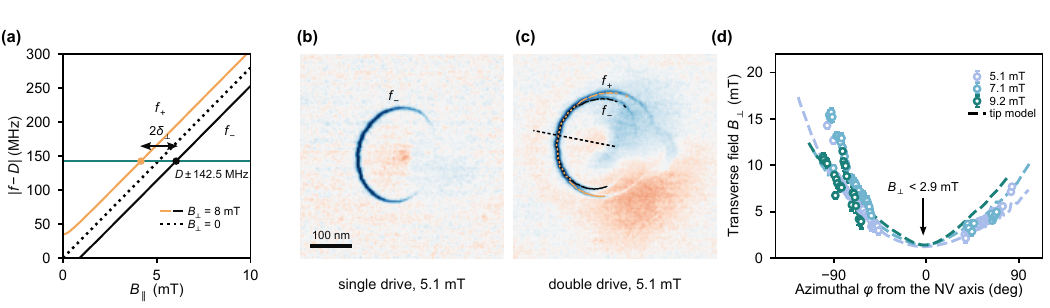}
    \caption{Transverse field from the double drive. (a)~Detuning $|f-D|$ of the two transitions versus $B_\parallel$. Without a transverse field (dotted), $f_+$ and $f_-$ have the same detuning. A transverse field of 8~mT (solid; orange $f_+$, black $f_-$) separates them, so that the two tones at $D \pm 5\Delta f = D \pm 142.5$~MHz meet them at fields $2\delta_\perp$ apart. (b,~c)~Frames at the 5.1~mT contour, centered on the high-field rings. With a single drive, only the ring of $f_-$ appears (b). With the double drive, the rings of $f_-$ and $f_+$ appear together (c). Their center lines are separate where $B_\perp$ is large and merge into one ring where it is small. The dashed line marks the in-plane projection of the NV axis. (d)~$B_\perp$ from the ring separation versus the azimuth $\varphi$ around the center of the rings, counted from the projection of the NV axis, on the 5.1, 7.1 and 9.2~mT contours, together with the tip model of Sec.~\ref{sec:model}. The error bars correspond to a ring-position error of 1~nm. Where the rings merge, from $\varphi = -51$ to $+45^\circ$, their separation is not resolved and only the upper limit $B_\perp \lesssim 2.9$~mT is obtained. Details: \SM, Sec.~VIII.}
    \label{fig:doubledrive}
\end{figure*}

A transverse field mixes the $m_s=0$ and $m_s=\pm1$ states and shifts both transitions upward, by $\delta_\perp \approx 3\gamma_e B_\perp^2/(2D)$ in field units, 0.37~mT at $B_\perp = 5$~mT~\cite{rondinMagnetometryNitrogenvacancyDefects2014}. In a single-drive frame this shift mimics a change of $B_\parallel$. Driving both tones $D \pm n\Delta f$ at once separates the two effects. The $f_-$ resonance lies at $|B_\parallel| = n\Delta f/\gamma_e + \delta_\perp$, and the $f_+$ resonance at $n\Delta f/\gamma_e - \delta_\perp$, so each contour splits into two rings $2\delta_\perp$ apart (Fig.~\ref{fig:doubledrive}(a)). We recorded such a series with the same NV and tip, as continuous-wave ODMR (21 frames).

Single-drive frames show one ring per level, whereas the double-drive frames from 5 to 10~mT show two rings that coincide on one side of the field maximum and separate by up to 15~nm on the other (Fig.~\ref{fig:doubledrive}(b,c)). With the spacing of the neighboring contour lines along the same radial line, the ring separation gives the field difference between the two resonances. The spin Hamiltonian then gives $B_\perp$ (\SM, Sec.~VIII). Along the 5--10~mT contours, $B_\perp$ rises from $\lesssim 2.9$~mT where the rings merge to 10--15~mT at the ends of the resolved arcs (Fig.~\ref{fig:doubledrive}(d)). The field is thus close to the NV axis on one side of the apex and tilted by up to $70^\circ$ from it on the other. Both rings come from the same frame, so their separation is free of drift. The asymmetry follows mainly from the direction of the NV axis: $B_\perp$ is smallest where the line from the tip to the NV runs nearly along the axis. An untilted, vertical line of magnetic charge reproduces this asymmetry (\SM, Sec.~IV). A coated cone fitted to the ring pairs is tilted by 27--33$^\circ$ (\SM, Sec.~III), but the transverse field constrains the tilt only weakly.

\section{Calibrated model of the tip}\label{sec:model}
To obtain the field also where it is not measured, we model the tip as a magnetic coating on a cone with a hemispherical apex and integrate the field over the coating~\cite{degen2009}. For each tip position, the NV spin, with its $^{15}$N nucleus, is evolved under the $\pi$ pulse, and the population of $m_s=0$ gives the simulated frame (Appendix~\ref{app:methods}). The frames do not determine the geometry of the tip: very different cones reproduce them once their apex height and magnetization are adjusted (\SM, Sec.~II). We therefore take the geometry from the datasheet and the tilt of $28^\circ$ from the cone fitted to the ring pairs. The apex height, the magnetization and the magnetized length of the coating are fitted to six low-field frames ($|B_\parallel| \leq 3$~mT). The fit places the apex 34~nm above the NV, more than the $\approx 10$~nm expected from the depth of the NV and a tapping amplitude of $\approx 4$~nm. A later double-drive run in contact mode, fitted with the same magnetization, places the apex 10~nm above the NV. The larger effective distance therefore most likely comes from the tapping oscillation, whose amplitude was not calibrated (\SM, Secs.~II, III and V). The fit gives $\mu_0 M_s = 0.76$~T, close to the 0.75~T of the cone fitted to the ring pairs at a similar height, and a magnetized length of 0.7~$\mu$m from the apex (\SM, Fig.~S2 and Table~S1). We then fix all parameters and fit only the position and in-plane rotation of the tip in each run.

\begin{figure*}[t]
    \centering
    \includegraphics[width=\textwidth]{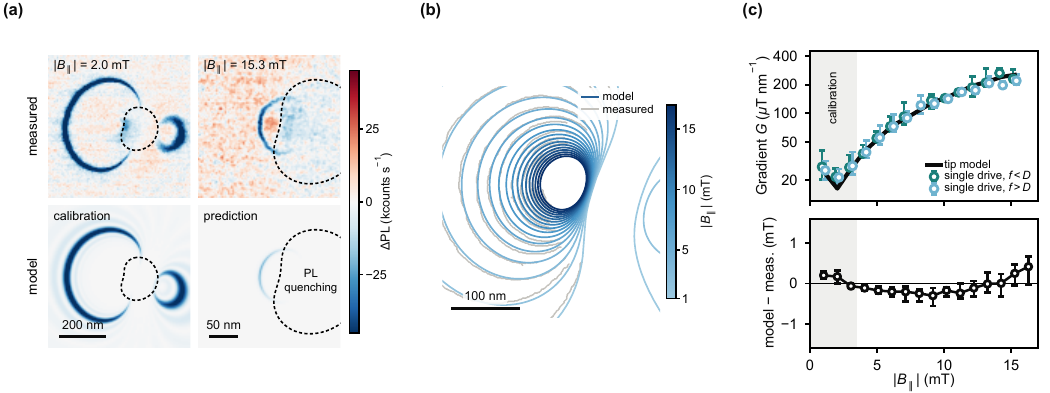}
    \caption{Calibrated tip model against the data, all model parameters fixed. (a)~Measured and modeled frames of the $f<D$ transition at $|B_\parallel| = 2.0$~mT, one of the six calibration frames, and at 15.3~mT, a prediction, shown enlarged. The color scale is that of Fig.~\ref{fig:frames}(e). The model includes the weaker ODMR dip in a transverse field but not the quenching by the coating. The dashed lines enclose the area where the fluorescence is quenched by more than 30\%. (b)~Model rings, where the model places the $f<D$ resonance including the shift by $B_\perp$, over the measured rings of Fig.~\ref{fig:gradient}(a). The model rings continue toward the center, where the quenching hides the measured rings. (c)~Top: gradient $G$ versus $|B_\parallel|$ for the two transitions of Fig.~\ref{fig:gradient}(c) and for the model along the measured contours. Bottom: model minus measured field at the rings of both transitions, computed with the resonance condition of each transition (median and interquartile range per contour). The six calibration frames lie in the shaded range. Details: \SM, Secs.~II and III.}
    \label{fig:model}
\end{figure*}

With these parameters, the model places all 31 contours within a median of 6~nm of the measured rings, and within 2~nm above 9~mT (Fig.~\ref{fig:model}(b)). Computed with the resonance condition of each transition, the field misfit is 0.34~mT rms, and the median at each level is within 0.3~mT except at the innermost one (+0.4~mT at 16.3~mT; Fig.~\ref{fig:model}(c)). The model predicts the 15.3~mT frames, far outside the calibration (Fig.~\ref{fig:model}(a)). It reproduces the gradient within 9\% from 5 to 16~mT, and gives 0.82 times the measured gradient on the outer contours (Fig.~\ref{fig:model}(c)). It also predicts the transverse field of the double drive, with a median ratio of 0.90 and its minimum where the rings merge (Fig.~\ref{fig:doubledrive}(d)). A uniformly magnetized coated cone therefore describes the field of the tip from 300~nm down to $\approx 30$~nm from the field maximum, where the quenching hides the rings. There the model places the steepest gradients, up to 1.1~mT\,nm$^{-1}$ (Fig.~\ref{fig:gradient}(b)); every gradient above 0.5~mT\,nm$^{-1}$ lies where the coating quenches the fluorescence by more than 30\%, optically and by mixing the spin states in the transverse field. At these gradients, neighboring contours are at most 2~nm apart, two pixels of the frames. Resolving them needs smaller pixels and a readout that is not quenched by the coating.

The pseudo-pole model of thin-film MFM tips~\cite{haberle2012} describes the coating as a line of magnetic charge along the tip axis. Even fitted to all contours, it misses them by 1.2~mT rms: its field is about 1~mT too strong on the outer contours and up to 0.7~mT too weak near the apex (\SM, Sec.~IV). To match the contours, the model also needs a charge on the apex face, and the line must end. With the line density given by the coating geometry, the line ends after 0.7~$\mu$m, the magnetized length of the cone. Every cone geometry within the specifications needs a magnetized length of 0.5--1.1~$\mu$m, so the contours point to a magnetization confined to about the first micrometer of the coating. How the coating is magnetized far from the apex can differ between tips~\cite{sakarQuantumCalibratedMagnetic2021}.

The magnetization of 0.76~T holds only for the assumed geometry: cones within the specifications of the tip, each with its own apex height, reproduce the contours equally well with $\mu_0 M_s$ from 0.64 to 2.40~T (\SM, Sec.~IV). It can be determined once the coating geometry is measured, for example by electron microscopy.

\section{Discussion}\label{sec:discussion}
Compared with earlier NV maps of commercial tips, the contours cover a ten times wider field range without a bias field, sample the field 100 times more finely, and give the gradient directly. The multi-fringe images of Ref.~\cite{haberle2013high} covered $\pm 0.8$~mT around a 7.8~mT bias and did not reach the apex. The point-by-point map of Ref.~\cite{sakarQuantumCalibratedMagnetic2021} sampled a 100~nm grid and measured the full vector at the tip center and its change with tip height. Here the double drive gives the transverse component along the rings, and the calibrated model predicts the full vector at every tip position, including the center (\SM, Sec.~X). The $\approx0.2~\mathrm{mT\,nm^{-1}}$ of the last resolved contours matches custom-made tips, and the model suggests larger values below the apex. Scanning gradiometry with an oscillating NV probe addresses nanotesla fields and weak gradients~\cite{huxter2022}. The resonance contours cover the opposite regime, the steep gradients near the apex. In earlier spin addressing with a tip gradient, the field was not calibrated and its transverse component lowered the ODMR contrast~\cite{grinolds2011quantum}. For magnetic resonance with such a tip, the large transverse field of a ferromagnetic coating is usually a drawback, because it tilts the quantization axis of the NV and of nearby spins. Here it is measured by the double drive and predicted by the calibrated model, so it becomes a known part of the field.

The method is experimentally simple and requires neither an NV scanning probe nor a bias magnet, and uses rectangular pulses. The contour values depend only on $D$ and $\gamma_e$. For apex--NV distances of 4--34~nm, the fitted 3--13~mT contours move by at most 4~nm (\SM, Sec.~II), so a shallow NV center in a bulk diamond can be used as a calibrated sensor without knowing its exact depth. Rings also appear with two other NV centers of the same diamond, 5.8 and 7--8~nm deep, scanned in contact mode with other tips, at fields up to 20.4~mT (\SM, Sec.~IX). Its depth sets how close to the apex the field is sampled, and its axis, one of the four $\langle 111\rangle$ directions, sets which field component the contours trace. The tip is calibrated once, with six frames. One transition and a faster line rate shorten a map, at the cost of photons per pixel. The main systematic uncertainty is the lateral calibration of the scanner (\SM, Sec.~VII).

\section{Conclusion and outlook}\label{sec:conclusion}
In conclusion, we have imaged the stray field of a commercial thin-film MFM tip near its apex with a single shallow NV center in bulk diamond, by two-dimensional pulsed ODMR. Each frame traces one contour of the field along the NV axis, whose value is set by the zero-field splitting and the gyromagnetic ratio alone. The spacing of neighboring contours gives the lateral gradient with nanometer sampling, up to 16~mT and 0.2~mT\,nm$^{-1}$. Driving both NV transitions at once also gives the transverse field, free of drift. A model of the coated tip, calibrated on six low-field frames, predicts the vector field of the tip, also near the apex where the fluorescence is quenched and no rings are measured. The contours require a magnetization confined to about the first micrometer of the coating, whereas the pseudo-pole model of thin-film tips assumes the full coating to be magnetized. The magnetization of the coating follows only once its geometry is known. The calibrated tip could also supply both the bias field and the gradient for nanoscale NMR.

For MFM, such a map calibrates the tip at the length scale that sets its resolution. A second map at a known lift height would fix the vertical field through the source-free propagation of the field~\cite{casolaProbingCondensedMatter2018}. For nanoscale MRI, NV centers detect the statistical polarization of nanoscale samples, which does not depend on the field~\cite{staudacherNuclearMagneticResonance2013,maminNanoscaleNuclearMagnetic2013}. The calibrated tip also provides the working point: in the tip model, the field is parallel to the NV axis on the 17.7~mT contour, 34~nm from the field maximum, and stays within $2^\circ$ of the axis over about $14\times8$~nm$^2$. On the innermost measured contour (17.3~mT), the merged rings of the double drive show that the field is within $13^\circ$ of the NV axis (\SM, Sec.~VIII). With the tip at rest, the gradient of 0.2--0.3~mT\,nm$^{-1}$ shifts the proton resonance by 8.5--13~kHz per nm, so proton lines of 10--30~kHz resolve positions to 1--3~nm, the scale of the DNA double helix and of small proteins. A 40~$\mu$s XY8 sequence selects a proton slice of $\approx 2.6$~nm. Scanning the pulse spacing or the tip moves this slice through the sample, and the image follows by deconvolution with the slice shape given by the calibrated tip, as in force-detected MRI~\cite{degen2009}. The signal per voxel sets the limit: a $(1~\mathrm{nm})^3$ voxel of a protein holds about 50 protons and gives 20--50~nT at an NV 6--8~nm deep, i.e., minutes of averaging per voxel.

\section*{Author contributions}
R.G.B. performed the experiments, developed the contour, gradient and double-drive analyses, implemented the tip model and refitted it, analyzed the data and prepared the manuscript. A.B.U. developed the forward simulation of the NV response to the coated tip, with the integrated field of the magnetic coating and the full spin dynamics under the microwave pulse, and the method to fit it to the low field frames. J.C. supervised the theoretical work and contributed to the interpretation of the simulations. B.K. helped with the MFM tips and contributed to the discussion of the results. F.J. conceived and supervised the project and contributed to the interpretation of the results. All authors discussed the results and reviewed the manuscript.

\begin{acknowledgments}
We thank Philip R. Hemmer for fruitful discussions in the early stage of the experiments, and Genko Genov and Baha Sakar for helpful discussions. R.G.B., B.K., and F.J. acknowledge support from the BMFTR via the projects QSENS (\mbox{03ZK110AB}) and Diaqnos (\mbox{13N16463}), the Carl Zeiss Foundation via the project Ultrasens-Vir (No.~\mbox{P2022-06-007}), the DFG via projects No.~387073854, No.~445243414, No.~491245864, No.~546850640, and No.~560722984, the joint DFG/JST ASPIRE program via project No.~554644981, the ERC via the Synergy Grant HyperQ (No.~85643), and the EU via the H2020 projects FLORIN (101086142), MultiQS, and QUANTiMS (\mbox{25IEM04}). A.B.U. acknowledges financial support from the IKUR Strategy (\mbox{IKUR-IKA-23/04}). J.C. acknowledges support from the European Union's Horizon Europe research and innovation programme under Grant Agreement No.~101135742 (QUENCH), from the Agencia Estatal de Investigación through the project Modelizado, Optimización, y Esquemas de Magnetometría en Centros de Color (\mbox{PID2024-161371NB-C21}), and from the Basque Government under Grant No.~IT1887-26.
\end{acknowledgments}

\section*{Data availability}
The data and the analysis and simulation code are available from the authors upon reasonable request.

\appendix

\section{Methods}\label{app:methods}
\textit{Sample and setup.} The NV centers were created by implantation of $^{15}$N ions (2--5~keV) into an isotopically purified $^{12}$C layer on a diamond solid immersion lens~\cite{siyushev2010,findler2020}. The depth of the NV center, 6--8~nm, is estimated from its Hahn-echo time ($T_2 = 15~\mu$s). This time lies between those of two centers of the same diamond whose depths, 5.8 and 7--8~nm, were measured with the NMR signal of surface protons~\cite{pham2016}. With the tapping tip on average a few nanometers above the surface, the apex lies $\approx 10$~nm above the NV. A home-built confocal microscope (532~nm excitation) is combined with an AFM (JPK NanoWizard~3). A 20~$\mu$m copper wire delivers the MW field, and the experiment is controlled with Qudi~\cite{binder2017qudi} (\SM, Secs.~V and VI).

\textit{Measurement.} The tip (Team Nanotec HR-MFM, coating 15--25~nm, coated apex radius below 25~nm) was operated in tapping mode at 78.8~kHz with an amplitude of $\approx 4$~nm. The pulses run unsynchronized with the cantilever, and the photons are binned into pixels with the AFM line clock (0.5~Hz line rate). For the double drive, the laser and both tones were on continuously.

\textit{Ring analysis.} The frames are corrected for the background (mean of all frames, smoothed with a Gaussian of $\sigma = 9.8$~nm) and for the drift of the tip, measured from the MW-independent fluorescence. Ring center lines are found by band-pass filtering. Points where the fluorescence is quenched by more than 30\% are discarded, since there the center lines follow the edge of the quenched area (\SM, Sec.~VII).

\textit{Tip model.} The tip field is that of an outer minus an inner uniformly magnetized cone with a hemispherical apex~\cite{degen2009}, ending at the magnetized length. The cone has a full angle of $7^\circ$, a coated apex radius of 24~nm and a coating of 19~nm, within the datasheet values. The spin dynamics includes the $^{15}$N hyperfine coupling. Six frames, coarse-grained to $50\times50$ pixels, were fitted with the apex height, $\mu_0 M_s$, the magnetized length, the azimuths of the tilt and of the NV axis, the Rabi frequency and the NV position free (\SM, Sec.~II). For the predictions, only the NV position and an in-plane rotation were fitted to all contours (\SM, Sec.~III).

\nocite{araiFourierMagneticImaging2015,Cullity2009,felton2009hyperfine,hong2012coherent,loubser1977optical,loubser1978esr,novotnyPrinciplesNanoOptics2012,thiaville1997measurement}

\bibliography{references}

@article{degen2009,
  title = {Nanoscale Magnetic Resonance Imaging},
  author = {Degen, C. L. and Poggio, M. and Mamin, H. J. and Rettner, C. T. and Rugar, D.},
  year = 2009,
  month = feb,
  journal = {Proceedings of the National Academy of Sciences},
  volume = {106},
  number = {5},
  pages = {1313--1317},
  publisher = {Proceedings of the National Academy of Sciences},
  doi = {10.1073/pnas.0812068106},
  urldate = {2026-09-17},
  langid = {english}
}

@article{staudacherNuclearMagneticResonance2013,
  title = {Nuclear {{Magnetic Resonance Spectroscopy}} on a (5-{{Nanometer}})3 {{Sample Volume}}},
  author = {Staudacher, T. and Shi, F. and Pezzagna, S. and Meijer, J. and Du, J. and Meriles, C. A. and Reinhard, F. and Wrachtrup, J.},
  year = 2013,
  month = feb,
  journal = {Science},
  volume = {339},
  number = {6119},
  pages = {561--563},
  publisher = {American Association for the Advancement of Science},
  doi = {10.1126/science.1231675},
  urldate = {2025-12-12}
}

@article{maminNanoscaleNuclearMagnetic2013,
  title = {Nanoscale {{Nuclear Magnetic Resonance}} with a {{Nitrogen-Vacancy Spin Sensor}}},
  author = {Mamin, H. J. and Kim, M. and Sherwood, M. H. and Rettner, C. T. and Ohno, K. and Awschalom, D. D. and Rugar, D.},
  year = 2013,
  month = feb,
  journal = {Science},
  volume = {339},
  number = {6119},
  pages = {557--560},
  publisher = {American Association for the Advancement of Science},
  doi = {10.1126/science.1231540},
  urldate = {2025-12-12}
}

@article{grinoldsSubnanometreResolutionThreedimensional2014,
  title = {Subnanometre Resolution in Three-Dimensional Magnetic Resonance Imaging of Individual Dark Spins},
  author = {Grinolds, M. S. and Warner, M. and De Greve, K. and Dovzhenko, Y. and Thiel, L. and Walsworth, R. L. and Hong, S. and Maletinsky, P. and Yacoby, A.},
  year = 2014,
  month = apr,
  journal = {Nature Nanotechnology},
  volume = {9},
  number = {4},
  pages = {279--284},
  issn = {1748-3395},
  doi = {10.1038/nnano.2014.30},
  langid = {english},
  pmid = {24658168}
}

@article{grinolds2011quantum,
  title = {Quantum Control of Proximal Spins Using Nanoscale Magnetic Resonance Imaging},
  author = {Grinolds, M. S. and Maletinsky, P. and Hong, S. and Lukin, M. D. and Walsworth, R. L. and Yacoby, A.},
  journal = {Nature Physics},
  volume = {7},
  pages = {687--692},
  year = {2011},
  doi = {10.1038/nphys1999}
}

@article{hong2012coherent,
  title = {Coherent, Mechanical Control of a Single Electronic Spin},
  author = {Hong, Sungkun and Grinolds, Michael S. and Maletinsky, Patrick and Walsworth, Ronald L. and Lukin, Mikhail D. and Yacoby, Amir},
  journal = {Nano Letters},
  volume = {12},
  pages = {3920--3924},
  year = {2012},
  doi = {10.1021/nl300775c}
}

@article{araiFourierMagneticImaging2015,
  title = {Fourier Magnetic Imaging with Nanoscale Resolution and Compressed Sensing Speed-up Using Electronic Spins in Diamond},
  author = {Arai, K. and Belthangady, C. and Zhang, H. and Bar-Gill, N. and DeVience, S. J. and Cappellaro, P. and Yacoby, A. and Walsworth, R. L.},
  journal = {Nature Nanotechnology},
  volume = {10},
  pages = {859--864},
  year = {2015},
  doi = {10.1038/nnano.2015.171},
}

@article{haberle2012,
  title = {Towards Quantitative Magnetic Force Microscopy: Theory and Experiment},
  shorttitle = {Towards Quantitative Magnetic Force Microscopy},
  author = {H{\"a}berle, Thomas and Haering, Felix and Pfeifer, Holger and Han, Luyang and Achinuq, Barat and Wiedwald, Ulf and Herr, Ulrich and Koslowski, Berndt},
  year = 2012,
  month = apr,
  journal = {New Journal of Physics},
  volume = {14},
  number = {4},
  pages = {043044},
  publisher = {IOP Publishing},
  issn = {1367-2630},
  doi = {10.1088/1367-2630/14/4/043044},
  urldate = {2026-10-28},
  langid = {english}
}

@article{sakarQuantumCalibratedMagnetic2021,
  title = {Quantum Calibrated Magnetic Force Microscopy},
  author = {Sakar, B. and Liu, Y. and Sievers, S. and Neu, V. and Lang, J. and Osterkamp, C. and Markham, M. L. and {\"O}zt{\"u}rk, O. and Jelezko, F. and Schumacher, H. W.},
  journal = {Physical Review B},
  volume = {104},
  pages = {214427},
  year = {2021},
  doi = {10.1103/PhysRevB.104.214427},
}

@article{tetienneMagneticfielddependentPhotodynamicsSingle2012,
  title   = {Magnetic-field-dependent photodynamics of single {NV} defects in diamond: an application to qualitative all-optical magnetic imaging},
  author  = {Tetienne, J.-P. and Rondin, L. and Spinicelli, P. and Chipaux, M. and Debuisschert, T. and Roch, J.-F. and Jacques, V.},
  journal = {New Journal of Physics},
  volume  = {14},
  number  = {10},
  pages   = {103033},
  year    = {2012},
  doi     = {10.1088/1367-2630/14/10/103033}
}

@article{angerEnhancementQuenchingSingleMolecule2006,
  title   = {Enhancement and Quenching of Single-Molecule Fluorescence},
  author  = {Anger, Pascal and Bharadwaj, Palash and Novotny, Lukas},
  journal = {Physical Review Letters},
  volume  = {96},
  number  = {11},
  pages   = {113002},
  year    = {2006},
  doi     = {10.1103/PhysRevLett.96.113002}
}

@article{casolaProbingCondensedMatter2018,
  title = {Probing Condensed Matter Physics with Magnetometry Based on Nitrogen-Vacancy Centres in Diamond},
  author = {Casola, Francesco and {van der Sar}, Toeno and Yacoby, Amir},
  year = 2018,
  month = jan,
  journal = {Nature Reviews Materials},
  volume = {3},
  pages = {17088},
  issn = {2058-8437},
  doi = {10.1038/natrevmats.2017.88},
  urldate = {2025-12-12}
}

@article{balasubramanianNanoscaleImagingMagnetometry2008,
  title = {Nanoscale Imaging Magnetometry with Diamond Spins under Ambient Conditions},
  author = {Balasubramanian, Gopalakrishnan and Chan, I. Y. and Kolesov, Roman and {Al-Hmoud}, Mohannad and Tisler, Julia and Shin, Chang and Kim, Changdong and Wojcik, Aleksander and Hemmer, Philip R. and Krueger, Anke and Hanke, Tobias and Leitenstorfer, Alfred and Bratschitsch, Rudolf and Jelezko, Fedor and Wrachtrup, J{\"o}rg},
  year = 2008,
  month = oct,
  journal = {Nature},
  volume = {455},
  number = {7213},
  pages = {648--651},
  issn = {1476-4687},
  doi = {10.1038/nature07278},
  langid = {english},
  pmid = {18833276}
}

@article{siyushev2010,
  title = {Monolithic Diamond Optics for Single Photon Detection},
  author = {Siyushev, P. and Kaiser, F. and Jacques, V. and Gerhardt, I. and Bischof, S. and Fedder, H. and Dodson, J. and Markham, M. and Twitchen, D. and Jelezko, F. and Wrachtrup, J.},
  year = 2010,
  month = dec,
  journal = {Applied Physics Letters},
  volume = {97},
  number = {24},
  pages = {241902},
  issn = {0003-6951},
  doi = {10.1063/1.3519849},
  urldate = {2026-09-18}
}

@article{binder2017qudi,
  title = {Qudi: {{A}} Modular Python Suite for Experiment Control and Data Processing},
  shorttitle = {Qudi},
  author = {Binder, Jan M. and Stark, Alexander and Tomek, Nikolas and Scheuer, Jochen and Frank, Florian and Jahnke, Kay D. and M{\"u}ller, Christoph and Schmitt, Simon and Metsch, Mathias H. and Unden, Thomas and Gehring, Tobias and Huck, Alexander and Andersen, Ulrik L. and Rogers, Lachlan J. and Jelezko, Fedor},
  year = 2017,
  month = jan,
  journal = {SoftwareX},
  volume = {6},
  pages = {85--90},
  issn = {2352-7110},
  doi = {10.1016/j.softx.2017.02.001},
  url = {https://doi.org/10.1016/j.softx.2017.02.001},
  urldate = {2026-09-14}
}

@article{findler2020,
  title = {Indirect Overgrowth as a Synthesis Route for Superior Diamond Nano Sensors},
  author = {Findler, Christoph and Lang, Johannes and Osterkamp, Christian and Nesl{\'a}dek, Milo{\v s} and Jelezko, Fedor},
  year = 2020,
  month = dec,
  journal = {Scientific Reports},
  volume = {10},
  number = {1},
  pages = {22404},
  publisher = {Nature Publishing Group},
  issn = {2045-2322},
  doi = {10.1038/s41598-020-79943-2},
  urldate = {2026-09-18},
  copyright = {2020 The Author(s)},
  langid = {english}
}

@article{chanceMolecularFluorescenceEnergy1978,
  title   = {Molecular Fluorescence and Energy Transfer Near Interfaces},
  author  = {Chance, R. R. and Prock, A. and Silbey, R.},
  journal = {Advances in Chemical Physics},
  volume  = {37},
  pages   = {1--65},
  year    = {1978},
  doi     = {10.1002/9780470142561.ch1}
}

@book{novotnyPrinciplesNanoOptics2012,
  title     = {Principles of Nano-Optics},
  author    = {Novotny, Lukas and Hecht, Bert},
  edition   = {2},
  publisher = {Cambridge University Press},
  address   = {Cambridge},
  year      = {2012}
}

@article{schellScanningSingleQuantum2014,
  title   = {Scanning Single Quantum Emitter Fluorescence Lifetime Imaging: Quantitative Analysis of the Local Density of Photonic States},
  author  = {Schell, Andreas W. and Engel, Philip and Werra, Julia F. M. and Wolff, Christian and Busch, Kurt and Benson, Oliver},
  journal = {Nano Letters},
  volume  = {14},
  number  = {5},
  pages   = {2623--2627},
  year    = {2014}
}

@article{beamsNanoscaleFluorescenceLifetime2013,
  title   = {Nanoscale Fluorescence Lifetime Imaging of an Optical Antenna with a Single Diamond {NV} Center},
  author  = {Beams, Ryan and Smith, Dallas and Johnson, Timothy W. and Oh, Sang-Hyun and Novotny, Lukas and Vamivakas, A. Nick},
  journal = {Nano Letters},
  volume  = {13},
  number  = {8},
  pages   = {3807--3811},
  year    = {2013}
}

@article{rondinMagnetometryNitrogenvacancyDefects2014,
  title = {Magnetometry with Nitrogen-Vacancy Defects in Diamond},
  author = {Rondin, L and Tetienne, J-P and Hingant, T and Roch, J-F and Maletinsky, P and Jacques, V},
  year = 2014,
  month = may,
  journal = {Reports on Progress in Physics},
  volume = {77},
  number = {5},
  pages = {056503},
  publisher = {IOP Publishing},
  issn = {0034-4885},
  doi = {10.1088/0034-4885/77/5/056503},
  urldate = {2025-12-13},
  langid = {english}
}

@article{huxter2022,
  title = {Scanning Gradiometry with a Single Spin Quantum Magnetometer},
  author = {Huxter, W. S. and Palm, M. L. and Davis, M. L. and Welter, P. and Lambert, C.-H. and Trassin, M. and Degen, C. L.},
  year = 2022,
  journal = {Nature Communications},
  volume = {13},
  pages = {3761},
  doi = {10.1038/s41467-022-31454-6}
}

@article{pham2016,
  title = {{NMR} technique for determining the depth of shallow nitrogen-vacancy centers in diamond},
  author = {Pham, Linh M. and DeVience, Stephen J. and Casola, Francesco and Lovchinsky, Igor and Sushkov, Alexander O. and Bersin, Eric and Lee, Junghyun and Urbach, Elana and Cappellaro, Paola and Park, Hongkun and Yacoby, Amir and Lukin, Mikhail and Walsworth, Ronald L.},
  journal = {Physical Review B}, volume = {93}, number = {4}, pages = {045425}, year = {2016},
  doi = {10.1103/PhysRevB.93.045425}
}

@misc{supp,
  note = {See Supplemental Material at [URL] for the setup and sample, the contour analysis, the integrated tip model and its fit, the double-drive analysis, the prediction of the model, effective tip models and the model-free reconstruction, the uncertainty budget.},
  year = {2026},
}

@article{kazakova2019frontiers,
  author  = {Kazakova, O. and Puttock, R. and Barton, C. and Corte-Le{\'o}n, H. and Jaafar, M. and Neu, V. and Asenjo, A.},
  title   = {Frontiers of magnetic force microscopy},
  journal = {Journal of Applied Physics}, volume = {125}, number = {6}, pages = {060901}, year = {2019},
  doi     = {10.1063/1.5050712}
}

@article{vanschendel2000method,
  author  = {van Schendel, P. J. A. and Hug, H. J. and Stiefel, B. and Martin, S. and G{\"u}ntherodt, H.-J.},
  title   = {A method for the calibration of magnetic force microscopy tips},
  journal = {Journal of Applied Physics}, volume = {88}, number = {1}, pages = {435--445}, year = {2000},
  doi     = {10.1063/1.373678}
}

@article{thiaville1997measurement,
  author  = {Thiaville, A. and Belliard, L. and Majer, D. and Zeldov, E. and Miltat, J.},
  title   = {Measurement of the stray field emanating from magnetic force microscope tips by Hall effect microsensors},
  journal = {Journal of Applied Physics}, volume = {82}, number = {7}, pages = {3182--3191}, year = {1997},
  doi     = {10.1063/1.365623}
}

@article{haberle2013high,
  author  = {H{\"a}berle, T. and Schmid-Lorch, D. and Karrai, K. and Reinhard, F. and Wrachtrup, J.},
  title   = {High-Dynamic-Range Imaging of Nanoscale Magnetic Fields Using Optimal Control of a Single Qubit},
  journal = {Physical Review Letters}, volume = {111}, number = {17}, pages = {170801}, year = {2013},
  doi     = {10.1103/PhysRevLett.111.170801}
}

@article{felton2009hyperfine,
  author  = {Felton, S. and Edmonds, A. M. and Newton, M. E. and Martineau, P. M. and Fisher, D. and Twitchen, D. J. and Baker, J. M.},
  title   = {Hyperfine interaction in the ground state of the negatively charged nitrogen vacancy center in diamond},
  journal = {Phys. Rev. B},
  volume  = {79},
  pages   = {075203},
  year    = {2009},
  doi     = {10.1103/PhysRevB.79.075203}
}

@article{barrySensitivityOptimizationNVdiamond2020,
  title = {Sensitivity optimization for {NV}-diamond magnetometry},
  volume = {92},
  url = {https://link.aps.org/doi/10.1103/RevModPhys.92.015004},
  doi = {10.1103/RevModPhys.92.015004},
  number = {1},
  urldate = {2025-12-15},
  journal = {Reviews of Modern Physics},
  publisher = {American Physical Society},
  author = {Barry, John F. and Schloss, Jennifer M. and Bauch, Erik and Turner, Matthew J. and Hart, Connor A. and Pham, Linh M. and Walsworth, Ronald L.},
  month = mar,
  year = {2020},
  pages = {015004},
}

@book{Cullity2009,
  author    = {Cullity, B. D. and Graham, C. D.},
  title     = {Introduction to Magnetic Materials},
  edition   = {2},
  publisher = {Wiley-IEEE Press},
  address   = {Hoboken, NJ},
  year      = {2009},
}

@article{loubser1977optical,
  title   = {Optical spin-polarisation in a triplet state in irradiated and annealed type 1b diamonds},
  author  = {Loubser, J. H. N. and van Wyk, J. A.},
  journal = {Diamond Research},
  volume  = {11},
  year    = {1977},
}

@article{loubser1978esr,
  title   = {Electron spin resonance in the study of diamond},
  author  = {Loubser, J. H. N. and van Wyk, J. A.},
  journal = {Reports on Progress in Physics},
  volume  = {41},
  number  = {8},
  pages   = {1201--1248},
  year    = {1978},
  doi     = {10.1088/0034-4885/41/8/002},
}

\end{document}


\title{Supplemental Material: Nanoscale gradient imaging of a magnetic tip with a single spin in diamond}

\author{Raul Gonzalez Brouwer}
\thanks{Contact author: raul.gonzalez-brouwer@uni-ulm.de}
\affiliation{Institute for Quantum Optics, Ulm University, Albert-Einstein-Allee 11, 89081 Ulm, Germany}
\author{Ainitze Biteri Uribarren}
\affiliation{Department of Physical Chemistry, University of the Basque Country UPV/EHU, Apartado 644, 48080 Bilbao, Spain}
\affiliation{EHU Quantum Center, University of the Basque Country UPV/EHU, Leioa, Spain}
\author{Berndt Koslowski}
\affiliation{Institute for Quantum Optics, Ulm University, Albert-Einstein-Allee 11, 89081 Ulm, Germany}
\author{Jorge Casanova}
\affiliation{Department of Physical Chemistry, University of the Basque Country UPV/EHU, Apartado 644, 48080 Bilbao, Spain}
\affiliation{EHU Quantum Center, University of the Basque Country UPV/EHU, Leioa, Spain}
\author{Fedor Jelezko}
\affiliation{Institute for Quantum Optics, Ulm University, Albert-Einstein-Allee 11, 89081 Ulm, Germany}
\affiliation{Center for Integrated Quantum Science and Technology (IQST), 89081 Ulm, Germany}
\date{\today}

\maketitle

\pagestyle{plain}
\setcounter{page}{1}
\pagenumbering{arabic}

\tableofcontents
\newpage
\section{Numerical simulation}
\label{sec:simulation}

The objective of this section is to reconstruct the magnetic field induced by the magnetically coated MFM tip and, subsequently, to evaluate its gradient. To achieve this, we develop a model to reproduce the stray magnetic field induced by the tip, and we simulate the spatially resolved ODMR experiment. Then, we identify the set of parameters that provides the best agreement with the experimental data (Sec.~\ref{sec:forward-fit}).

\begin{figure}[!htbp]
    \centering
    \includegraphics[width=0.75\linewidth]{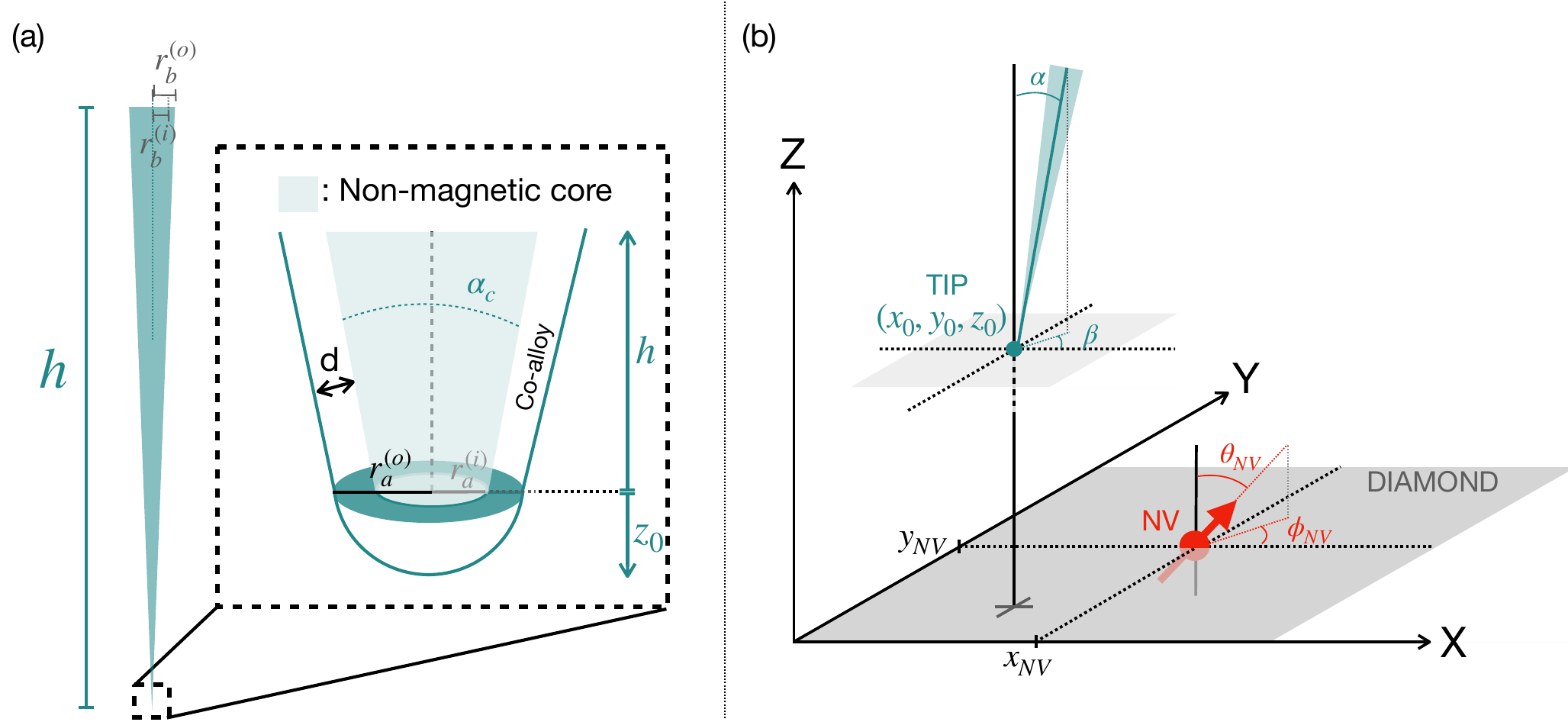}
    \caption{Scheme of the model. (a)~Magnetically coated MFM tip, with a zoom-in displaying all parameters that characterize it. (b)~Laboratory-frame $XYZ$ coordinate system. The NV center is located in the plane $Z=0$ at $(x_{\mathrm{NV}}, y_{\mathrm{NV}})$, with its orientation defined by the polar ($\theta_{\mathrm{NV}}$) and azimuthal ($\phi_{\mathrm{NV}}$) angles. This plane ($Z=0$) is parallel to the diamond surface and, therefore, to the plane of motion of the tip. The latter corresponds to $Z=z_0$ and is shown in light gray. The center of the tip apex is located at $(x_0,y_0,z_0)$, and the tilt of the tip is defined by the angles $\alpha$ and $\beta$.}
    \label{fig:tip-model}
\end{figure}

\paragraph{Tip model.} The magnetically coated MFM tip is modeled as a pair of concentric truncated cones, with magnetic material filling the space between them, and a magnetic hemisphere at the apex. Refer to Fig.~\ref{fig:tip-model}(a) for the scheme of the tip. The magnetic shell is assumed to be uniformly magnetized with saturation magnetization $M_s$, with the magnetization oriented along the symmetry axis of the cones. The geometry of the tip is fully defined by its height $h_o$, the thickness of the magnetic shell $d$, the cone opening angle $\alpha_c$ (full angle), which is assumed to be the same for both the outer and inner cones, and the apex radius $r_a^{(o)}$ of the outer cone. The hemisphere at the apex has radius $r_a^{(o)}$. The inner cone starts a distance $d$ above the outer apex along the axis and ends at the same height as the outer cone. The remaining parameters, namely the base radius of the outer and inner cones and the apex radius of the inner cone, are given by
\begin{equation}
    r_b^{(o)} = h_o \tan(\alpha_c/2) + r_a^{(o)}, \qquad
    r_a^{(i)} = r_a^{(o)} - d \cos(\alpha_c/2), \qquad
    r_b^{(i)} = (h_o - d) \tan(\alpha_c/2) + r_a^{(i)}.
    \label{eq:tip-geometry-radii}
\end{equation}
Two additional degrees of freedom, the polar ($\alpha$) and azimuthal ($\beta$) angles, determine the orientation of the symmetry axis of the tip with respect to the diamond surface; see Fig.~\ref{fig:tip-model}(b).

\paragraph{Magnetic field computation.} During scanning, the tip moves parallel to the diamond surface at fixed height $z_0$, sweeping $x_0$ and $y_0$. Unless otherwise specified, all coordinates are defined in the laboratory frame $XYZ$ illustrated in Fig.~\ref{fig:tip-model}(b). For each scanning position of the tip, the magnetic field at the NV center site $\mathbf{r}_{\mathrm{NV}}=(x_{\mathrm{NV}},y_{\mathrm{NV}},0)$ is computed as
\begin{equation}
    \mathbf{B}(\mathbf{r}_{\mathrm{NV}}) = \mathbf{B}^{(o)}(\mathbf{r}_{\mathrm{NV}}) - \mathbf{B}^{(i)}(\mathbf{r}_{\mathrm{NV}}) + \mathbf{B}^{\mathrm{hemi}}(\mathbf{r}_{\mathrm{NV}}).
    \label{eq:total-field}
\end{equation}
That is, the magnetic field contribution of a bulk cone defined by the inner-cone parameters ($\mathbf{B}^{(i)}$) is subtracted from the contribution of a bulk cone defined by the outer-cone parameters ($\mathbf{B}^{(o)}$). Then, the contribution of a bulk hemisphere at the truncated cone apex is added.

To compute $\mathbf{B}^{(o)}$ and $\mathbf{B}^{(i)}$, we use the model introduced in Ref.~\cite{degen2009}, which requires expressing the NV position in the tip reference frame in cylindrical coordinates. The tip frame is defined by the orthonormal basis
\begin{align}
    \hat{\mathbf{x}}_{\mathrm{tip}} &= (\cos\beta\cos\alpha,\, \sin\beta\cos\alpha,\, -\sin\alpha), \nonumber\\
    \hat{\mathbf{y}}_{\mathrm{tip}} &= (-\sin\beta,\, \cos\beta,\, 0), \nonumber\\
    \hat{\mathbf{z}}_{\mathrm{tip}} &= (\cos\beta\sin\alpha,\, \sin\beta\sin\alpha,\, \cos\alpha),
    \label{eq:tip-frame-basis}
\end{align}
with origin located at the apex center of the outer cone, $(x_0,y_0,z_0)$. The NV position is transformed from the laboratory frame into the tip frame according to
\begin{equation}
    \begin{bmatrix} x_t\\ y_t\\ z_t \end{bmatrix}
    = R \left( \begin{bmatrix} x_{\mathrm{NV}}\\ y_{\mathrm{NV}}\\ 0 \end{bmatrix} - \begin{bmatrix} x_0\\ y_0\\ z_0 \end{bmatrix} \right),
\end{equation}
where
\begin{equation}
    R = \begin{bmatrix}
        \cos\beta\cos\alpha & \sin\beta\cos\alpha & -\sin\alpha \\
        -\sin\beta & \cos\beta & 0 \\
        \cos\beta\sin\alpha & \sin\beta\sin\alpha & \cos\alpha
    \end{bmatrix}.
\end{equation}
The cylindrical coordinates in the tip frame are then
\begin{equation}
    r = \sqrt{x_t^2+y_t^2}, \qquad z = -z_t, \qquad \phi = \mathrm{atan2}(y_t,x_t),
    \label{eq:cylindrical}
\end{equation}
and the corresponding longitudinal and radial unit vectors are
\begin{equation}
    \hat{\mathbf{u}}_z=-\hat{\mathbf{z}}_{\mathrm{tip}}, \qquad
    \hat{\mathbf{u}}_r= \frac{x_t\hat{\mathbf{x}}_{\mathrm{tip}} + y_t\hat{\mathbf{y}}_{\mathrm{tip}}}{\sqrt{x_t^2+y_t^2}}.
\end{equation}
Following the model in Ref.~\cite{degen2009}, the magnetic field contributions are
\begin{equation}
    \mathbf{B}^{(o/i)} = B_z^{(o/i)}(z,r)\,\hat{\mathbf{u}}_z + B_r^{(o/i)}(z,r)\,\hat{\mathbf{u}}_r,
    \label{eq:cone-field-form}
\end{equation}
where the explicit expressions for $B_z$ and $B_r$ are provided in the supplemental material of Ref.~\cite{degen2009}.

The contribution of the hemispherical cap to the magnetic field at the NV position, $\mathbf{B}^{\mathrm{hemi}}(\mathbf{r}_{\mathrm{NV}})$, is computed within the magnetic scalar potential formalism. Since the magnetization is uniform, only surface magnetic charges contribute, and the scalar magnetic potential is given by
\begin{equation}
    \phi_m(\mathbf{r}) = \frac{1}{4\pi} \int_S \frac{\sigma_m(\mathbf{r}')}{|\mathbf{r}-\mathbf{r}'|}\, dS',
\end{equation}
where $\sigma_m=\mathbf{M}\cdot\hat{\mathbf{n}}$ is the surface magnetic charge density. For the hemispherical cap, the total potential, $\phi_m^{\mathrm{hemi}}$, is obtained from two surface contributions: the flat disk, with $\sigma_m^{(1)}=-M_s$, and the hemispherical surface, with $\sigma_m^{(2)}(\theta)=M_s\cos\theta$, where $\theta$ is the polar angle measured from the magnetization axis. The magnetic field is then
\begin{equation}
    \mathbf{B}^{\mathrm{hemi}}(\mathbf{r}_{\mathrm{NV}}) = -\mu_0 \nabla \phi_m^{\mathrm{hemi}}(\mathbf{r}_{\mathrm{NV}}),
\end{equation}
which is evaluated numerically by summing the fields of the discretized surface charges.

Finally, the total magnetic field in Eq.~\eqref{eq:total-field} is projected onto three axes defined by the orientation of the NV center, which are chosen to be
\begin{align}
    \hat{x}_{\mathrm{NV}} &= (\cos\phi_{\mathrm{NV}}\cos\theta_{\mathrm{NV}},\, \sin\phi_{\mathrm{NV}}\cos\theta_{\mathrm{NV}},\, -\sin\theta_{\mathrm{NV}}), \nonumber\\
    \hat{y}_{\mathrm{NV}} &= (-\sin\phi_{\mathrm{NV}},\, \cos\phi_{\mathrm{NV}},\, 0), \nonumber\\
    \hat{z}_{\mathrm{NV}} &= (\cos\phi_{\mathrm{NV}}\sin\theta_{\mathrm{NV}},\, \sin\phi_{\mathrm{NV}}\sin\theta_{\mathrm{NV}},\, \cos\theta_{\mathrm{NV}}).
    \label{eq:nv-basis}
\end{align}
The magnetic field projections are computed as follows:
\begin{equation}
    B_\parallel = \mathbf{B}\cdot\hat{z}_{\mathrm{NV}}, \qquad
    B_x = \mathbf{B}\cdot\hat{x}_{\mathrm{NV}}, \qquad
    B_y = \mathbf{B}\cdot\hat{y}_{\mathrm{NV}}.
\end{equation}

\paragraph{Simulation of the ODMR frames.} Once the experimental setup is defined in the code, reproducing the ODMR experiment requires modeling the NV dynamics. This is achieved by defining the effective Hamiltonian of the NV center, which incorporates the surrounding magnetic environment computed with the previously described tip model as well as the applied microwave control. The static Hamiltonian reads
\begin{equation}
    \mathcal{H}_0 = D\left(S_z^2 - \tfrac{1}{3}S^2\right) + E\left(S_x^2 - S_y^2\right) + \gamma_e\left(B_\parallel S_z + B_x S_x + B_y S_y\right),
    \label{eq:static-hamiltonian}
\end{equation}
where $S_i$ are spin-1 operators, $D$ and $E$ denote the axial and transverse zero-field splitting parameters, and $\gamma_e$ is the electron gyromagnetic ratio. All the parameter values used in the simulation are specified in Table~\ref{tab:forward-fit}.

Including the microwave driving field, the total Hamiltonian becomes
\begin{equation}
    \mathcal{H}(t) = \mathcal{H}_0 + \sqrt{2}\,\Omega\, S_x \cos(\omega t),
    \label{eq:total-hamiltonian}
\end{equation}
where $\Omega$ and $\omega$ are the Rabi frequency and the driving frequency, respectively. The driving field is assumed to be oriented along the $\hat{x}_{\mathrm{NV}}$ direction. Numerical simulations show that, although in the central region, where the perpendicular magnetic field components are strongest, the signal exhibits small changes with the MW direction, the resonance rings, which constitute the most relevant feature, are insensitive to the choice of MW polarization. Therefore, to reduce the parameter space during the optimization process, the MW field is fixed along $\hat{x}_{\mathrm{NV}}$.

To reproduce the ODMR frame for a given carrier frequency $\omega$, we compute the probability of the NV center to remain in its initial state, $\rho_0=\ket{0}\bra{0}$, for each tip position $(x_0,y_0,z_0)$. That is, the NV is first initialized in the bright state $\rho_0$. A $\pi$ pulse is then applied, i.e., the NV evolves under the Hamiltonian of Eq.~\eqref{eq:total-hamiltonian} for a duration $t_{\pi}=1/(2\Omega)$. Finally, the probability of the NV to be in $\ket{0}$ is evaluated as
\begin{equation}
    \mathrm{Pr}(0)=\mathrm{Tr}\left(\ket{0}\bra{0}\, \rho_f\right),
    \label{eq:pr0}
\end{equation}
where $\rho_f$ represents the evolved NV state. This probability is assigned to the $(x_0,y_0)$ pixel. Repeating this procedure over all positions in the plane $Z=z_0$ yields the two-dimensional map.

\section{Calibration on six frames}
\label{sec:forward-fit}

The parameters were specified or constrained by fundamental principles, experimental evidence, the supplier's specifications of the probe (Sec.~\ref{sec:setup}) or values reported in the literature. The final tuning to best match the experimental ODMR frames was done using an optimization routine based on the Nelder--Mead algorithm, first in MATLAB and then in Python; the Python implementation reproduces the MATLAB result and adds the refinements described below.

In order to compare the numerical results with the experimentally obtained photoluminescence map, we normalize the experimental two-dimensional photon-count map to the interval $[0,1]$. This enables a direct comparison, since the NV photoluminescence signal is linearly proportional to the population of the bright state, $\mathrm{Pr}(0)$ in Eq.~\eqref{eq:pr0}. This is because the spin-dependent fluorescence can be written as~\cite{barrySensitivityOptimizationNVdiamond2020}
\begin{equation}
    \mathrm{PL} = \mathrm{Pr}(0)\,n_0 + \left[\mathrm{Pr}(+1)+\mathrm{Pr}(-1)\right] n_{\pm1} = n_{\pm1} + \mathrm{Pr}(0)\left(n_0-n_{\pm1}\right),
\end{equation}
where $n_0$ and $n_{\pm1}$ denote the average detected photon counts for the bright ($m_s=0$) and dark ($m_s=\pm1$) spin states, respectively, and we have used $\mathrm{Pr}(0)+\mathrm{Pr}(+1)+\mathrm{Pr}(-1)=1$. After normalization, the constant offset is removed, yielding a signal directly proportional to $\mathrm{Pr}(0)$. The simulated maps are normalized in the same way.

\begin{figure}[!htbp]
    \centering
    \includegraphics[width=\linewidth]{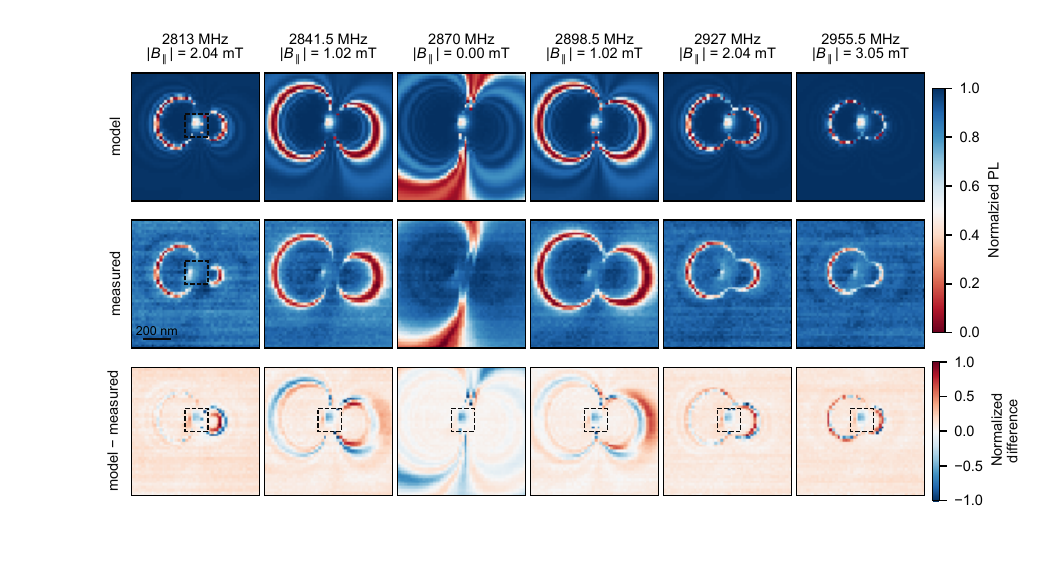}
    \caption{Result of the optimization (Table~\ref{tab:forward-fit}). The first row shows the simulated ODMR maps ($50\times50$ pixels) for the six characteristic frequencies. The second row shows the corresponding normalized and coarse-grained experimental maps (drift registered, background removed). The third row shows the difference between the simulated and experimental maps (calculated as the simulated maps minus the experimental maps), normalized to the range $[-1,1]$. The dashed squares mark the region excluded from the calculation of the mean squared error.}
    \label{fig:forward-fit}
\end{figure}

To reduce the computational cost of the optimization, the experimental maps were coarse-grained to $50\times50$ pixels (originally $1024\times1024$ pixels). Six representative microwave driving frequencies were selected to capture the evolution of the resonance rings,
\begin{equation}
    \omega/2\pi=\{2.813,\;2.8415,\;2.870,\;2.8985,\;2.9270,\;2.9555\}~\mathrm{GHz},
\end{equation}
i.e., $|B_\parallel| \leq 3$~mT. See Fig.~\ref{fig:forward-fit} for the ODMR maps corresponding to these frequencies. The cost function of the optimization algorithm was defined as the sum of the mean squared error between the coarse-grained normalized photon-count maps and the simulated ODMR maps for these six frequencies.

It is important to note that, in the experiments, when the MFM tip was positioned directly on top of the NV, fluorescence quenching was observed. Since the NV acts as an optical dipole, when it is in close proximity to the metallic tip, its electromagnetic field can couple to the tip, providing additional dissipative channels and modifying the NV emission. In addition, the tip can reflect and scatter the radiation emitted by the NV, further altering the observed photoluminescence response. These tip-induced optical phenomena were not captured by the simulations. To avoid this discrepancy, the frames were drift registered and the MW-independent background, common to all frequencies, was removed (Sec.~\ref{sec:contours}). However, this removal also affected the ODMR patterns close to the quenched area. For this reason, the central $180\times180~\mathrm{nm}^2$ square marked in Fig.~\ref{fig:forward-fit} was excluded from the optimization process; that is, the pixels within this region were not considered when calculating the mean squared error.

Compared with the MATLAB implementation, the Python fit includes the secular hyperfine coupling to the unpolarized $^{15}$N nucleus ($A_\parallel = 3.03$~MHz, $A_\perp = 3.65$~MHz~\cite{felton2009hyperfine}), which shifts $B_\parallel$ by $\pm A_\parallel/(2\gamma_e)$, so each frame is the average of two shifted frames. The $\pi$ pulse is treated in the rotating-wave approximation in the eigenbasis of $\mathcal{H}_0$, Eq.~\eqref{eq:static-hamiltonian}; both approximations change $\mathrm{Pr}(0)$ by less than $10^{-3}$ compared with the full electron--nuclear propagation in the lab frame. The height $h_o$ of the outer cone is fitted as the magnetized length of the coating.

The outcome of the optimization process is shown in Fig.~\ref{fig:forward-fit}. The simulated coarse-grained ODMR maps successfully reproduce the main features and overall spatial structure observed in the experimental maps. Table~\ref{tab:forward-fit} presents the optimized values of the parameters.

\paragraph{What the frames determine.} With all parameters free, the fit runs to the limits of the tip specifications and compensates with the apex height (49~nm above the NV) and the magnetization ($\mu_0 M_s = 1.32$~T). This tip still predicts all contours to 0.63~mT rms (Sec.~\ref{sec:prediction}), and parameter sets with apex heights of 10--55~nm and tilts of 12--50$^\circ$ fit almost as well. The six frames constrain the field 30--300~nm from the apex, but not the geometry. We therefore fix the geometry within the specifications and take the tilt $\alpha = 28^\circ$ from the double drive (Sec.~\ref{sec:vectorfits}). The free parameters are $z_0$, $\mu_0 M_s$, $h_o$, the azimuths $\beta$ and $\phi_\mathrm{NV}$, the Rabi frequency and the NV position. Left free, the tilt goes to $0^\circ$ (apex 46~nm above the NV, $\mu_0 M_s = 0.83$~T) with the same prediction of the contours and of the transverse field. Strain changes only the frame at $f = D$; $E = 2$~MHz lowers the cost by 4\% and larger values raise it, so we keep $E = 0$. The fitted Rabi frequency, 5.6~MHz, is close to the $\approx 6$~MHz of a Rabi measurement.

\paragraph{Apex height.} The fit places the apex surface 34.3~nm above the NV. The NV depth of 6--8~nm (main text, Appendix~A) and the mean height of the tapping tip, 3--5~nm, would give $\approx 10$~nm, and in contact mode the same tip model places the apex 10~nm above the NV (Sec.~\ref{sec:prediction}). The difference most likely comes from a tapping amplitude larger than estimated (Sec.~\ref{sec:setup}); the fitted value is an effective magnetic distance of the tapping tip. The model contours depend little on it: with all other parameters fixed, the radii of the 3--13~mT contours change by at most 4~nm for apex--NV distances of 4--34~nm. With the apex fixed 10~nm above the NV, the cost is 18\% higher and the contours are predicted only to 0.79~mT rms instead of 0.67~mT. With the whole 12~$\mu$m of coating magnetized, the best cost is 2.3 times as large.

\begin{table}[!htbp]
    \centering
    \caption{Set of simulation parameters yielding the best agreement with the six measured ODMR frames. The parameters marked $^\ast$ were optimized with the Nelder--Mead algorithm; the others were fixed.}
    \label{tab:forward-fit}
    \small
    \begin{tabular}{@{}llll@{}}
        \toprule
        Parameter & Value & Description & Justification \\
        \midrule
        \multicolumn{4}{@{}l}{\textit{Tip geometry}} \\
        $\alpha_c$ & $6.93^\circ$ & Full opening angle of the cones & $<10^\circ$ (supplier) \\
        $h_o^\ast$ & $0.73~\mu$m & Outer cone height (magnetized length) & coating $>9~\mu$m long (supplier) \\
        $r_a^{(o)}$ & $24.26$~nm & Outer apex radius & $<25$~nm (supplier) \\
        $d$ & $18.90$~nm & Magnetic shell thickness & 15--25~nm (supplier) \\
        $z_0^\ast$ & $58.57$~nm & Apex center above the NV (apex surface: 34.3~nm) & $\approx 10$~nm expected \\
        \midrule
        \multicolumn{4}{@{}l}{\textit{Magnetic properties}} \\
        $\mu_0 M_s^\ast$ & $0.76$~T & Saturation magnetization & $<1.79$~T of bulk Co~\cite{Cullity2009} \\
        \midrule
        \multicolumn{4}{@{}l}{\textit{Tip orientation}} \\
        $\alpha$ & $28^\circ$ & Tip tilt polar angle & double drive (Sec.~\ref{sec:vectorfits}) \\
        $\beta^\ast$ & $-105.7^\circ$ & Tip tilt azimuthal angle & scan frame of the fit \\
        \midrule
        \multicolumn{4}{@{}l}{\textit{NV configuration}} \\
        $\mathbf{r}_{\mathrm{NV}}^\ast$ & $(490.2,\, 403.4,\, 0)$~nm & NV position & scan frame of the fit \\
        $\phi_\mathrm{NV}^\ast$ & $-169.1^\circ$ & NV azimuthal angle & scan frame of the fit \\
        $\theta_\mathrm{NV}$ & $54.7^\circ$ & NV polar angle & crystal structure, (100) surface \\
        \midrule
        \multicolumn{4}{@{}l}{\textit{NV parameters}} \\
        $D$ & $2.87$~GHz & Axial zero-field splitting & Refs.~\cite{loubser1977optical,loubser1978esr} \\
        $E$ & 0 & Transverse zero-field splitting & NV in a $^{12}$C layer~\cite{sakarQuantumCalibratedMagnetic2021} \\
        $\gamma_e$ & $28.02$~GHz\,T$^{-1}$ & Gyromagnetic ratio of the electron & \\
        $\Omega^\ast/2\pi$ & $5.62$~MHz & Rabi frequency & measured: $\approx 6$~MHz \\
        $A_\parallel$, $A_\perp$ & 3.03, 3.65~MHz & $^{15}$N hyperfine coupling & Ref.~\cite{felton2009hyperfine} \\
        \bottomrule
    \end{tabular}
\end{table}

\section{Test of the calibrated model}
\label{sec:prediction}

The tip of Table~\ref{tab:forward-fit} was placed in the scan frames of the runs with all its parameters fixed. Its field (cone, inner cone and hemisphere) was recomputed in Python; as a check, a uniformly magnetized sphere built from two hemispheres reproduces the dipole field within $0.05\%$. Only the NV position and a common in-plane rotation of the tip tilt and the NV axis were fitted. Because ODMR measures $|B_\parallel|$, the model was compared with $|B_\parallel|$.

\paragraph{Contours of the single-drive run.} The placement was fitted to 1000 random points of the contours of both transitions (Sec.~\ref{sec:contours}); weighting every contour level equally gives the same placement within $2.8^\circ$ and $4$~nm. Over all 11094 contour points, $|B_\parallel|$ of the model misses the contour value by $0.67$~mT rms (Table~\ref{tab:prediction}). With the resonance condition of each transition, i.e., the model transition of the measured branch, computed with $B_\parallel$ and $B_\perp$, minus the frame frequency, divided by $\gamma_e$, the misfit is 0.34~mT rms. This is the measure of the main text and of Tables~\ref{tab:length}, \ref{tab:geometry-scan} and \ref{tab:linemodels}. Its median is within 0.3~mT at every level except the innermost one (16.3~mT, $+0.4$~mT; Fig.~4(c) of the main text). The median displacement of the contours is 8~nm in the fitted range ($|B_\parallel| \leq 3$~mT) and 2~nm above 8.5~mT. Along the measured contours, the predicted gradient is 0.82, 0.95, 0.98 and 1.09 times the measured one in the four bands of Table~\ref{tab:odmr-gradient}. With the apex fixed 10~nm above the NV (Sec.~\ref{sec:forward-fit}), the misfit is 0.79~mT rms; this model is 0.39 and 0.43~mT too weak at 4.5--8.5 and 8.5--12.5~mT, and its gradient is 1.24 times the measured one at 12.5--20~mT. The inner contours are needed to place the tip: fitted only to the contours below 4~mT, the NV position moves by 10~nm and the predicted field at 13--17~mT changes by 1.0~mT.

\begin{table}[!htbp]
    \centering
    \caption{Prediction of the calibrated tip for the contours of the single-drive run (3000 random contour points; parameters of Table~\ref{tab:forward-fit} fixed, placement fitted). Misfit: $|B_\parallel|$ of the model minus the contour value. Displacement: $|$misfit$|/G$ with the measured local gradient $G$.}
    \label{tab:prediction}
    \begin{tabular}{@{}lccc@{}}
        \toprule
        $|B_\parallel|$ (mT) & rms misfit (mT) & median signed misfit (mT) & median displacement (nm) \\
        \midrule
        0.5--4.5 & 0.53 & $-0.13$ & 7.6 \\
        4.5--8.5 & 0.73 & $-0.18$ & 4.0 \\
        8.5--12.5 & 0.92 & $-0.10$ & 2.3 \\
        12.5--20 & 0.72 & $-0.03$ & 1.7 \\
        all & 0.66 & $-0.13$ & 5.5 \\
        \bottomrule
    \end{tabular}
\end{table}

\paragraph{Transverse field of the double-drive run.} The same tip, with the rotation found for the single-drive run, was placed on the mid-lines of the double-drive ring pairs (Sec.~\ref{sec:doubledrive}) by fitting only the NV position and an offset ($B_0 = -0.32$~mT; $0.93$~mT rms on the mid-lines). This misfit is larger than for the single-drive run because whole rings are shifted: against the model, the rings of single frames are displaced by 5--8~nm at 14--17~mT and by 25--29~nm at 3--5~mT, changing gradually from frame to frame, as a residual drift over the 12~h series would. A free rotation, tilt direction or apex height lowers the misfit only to 0.81~mT. The ring separations are taken within one frame and are not affected. At the 240 rays with a resolved ring pair, the transverse field of the model agrees with the measured $B_\perp$ (Table~\ref{tab:bperp}) with a median ratio of $0.90$ and an rms difference of $2.1$~mT. Its minimum along each contour, $B_\perp = 1.2$--$1.4$~mT at $\varphi = -3$ to $0^\circ$ from the projection of the NV axis, falls inside the range where the rings merge ($-51$ to $+45^\circ$; Fig.~3(d) of the main text). With the tilt left free in the six-frame fit ($0^\circ$), the median ratio is 0.93.

\paragraph{Tilt from the ring pairs.}\label{sec:vectorfits} The tilt of the model was taken from a coated cone (geometry of Table~\ref{tab:forward-fit}, without the hemisphere) fitted to the inner and outer rings of the double drive, with the transverse shift $\delta_\perp(B_\perp)$ of the model itself and with apex position, NV azimuth, an offset, $\mu_0 M_s$ and the tilt free. For apex heights of 5--60~nm, it fits about equally well (0.79--0.87~mT rms), because a larger height and a larger tilt give similar contours and transverse fields. With the transverse field, the tilt is 27--33$^\circ$ and $\mu_0 M_s = 0.74$--0.75~T for apex heights of 5--34~nm; with $|B_\parallel|$ alone, the tilt is not determined. At an apex height of 10~nm, the cone fit gives 0.74~T and $28^\circ$, the tilt of the model; at 30--34~nm, close to the apex height of the calibration, it gives 0.75~T, within 2\% of the calibrated 0.76~T. Since an untilted line of charge reproduces the transverse field as well (Sec.~\ref{sec:charge}), the tilt is one choice consistent with the data.

\begin{figure}[!htbp]
    \centering
    \includegraphics[width=\linewidth]{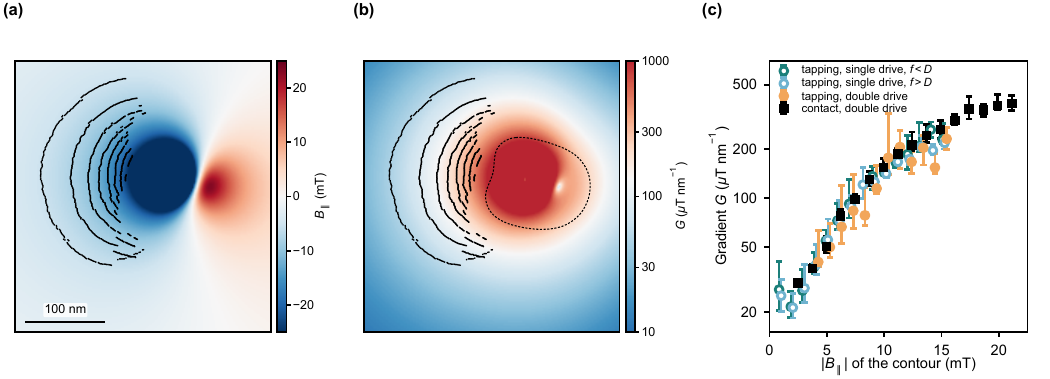}
    \caption{Contact-mode double drive. (a)~Mid-lines of the measured ring pairs (black; first sweep, 5.0--22.4~mT in steps of 2.5~mT), found along rays from the center of the quenched spot, on $B_\parallel$ of the calibrated tip model with the apex 10~nm above the NV (placement fitted to these rings). (b)~The same lines on the lateral gradient $G$ of the model (colors as in Fig.~2(b) of the main text); dashed: fluorescence quenched by more than 45\%. (c)~$G = 1.24~\mathrm{mT}/s$, with $s$ the spacing of mid-lines 1.24~mT apart (both sweeps; median and interquartile range per level), with the three tapping-mode ring sets of Fig.~2(c) of the main text.}
    \label{fig:contact}
\end{figure}

\paragraph{Contact mode.} A second double-drive series, in contact mode (two sweeps of 51 frames, tones $2000 + 17.4\,k$ and $3740 - 17.4\,k$~MHz in frame $k$), shows sharp ring pairs up to 25~mT. With only its placement and an offset fitted, the tip model reproduces these rings to 0.36~mT rms with the apex 10~nm above the NV (median misfit within $\pm 0.2$~mT in every 5~mT band), but only to 0.85~mT at the 34~nm of the tapping-mode calibration. With $\mu_0 M_s$ free as well, apex distances of 10--34~nm fit within 0.30--0.36~mT (0.76--0.91~T). For the same magnetization, the apex of the tip in contact is therefore 10~nm above the NV, consistent with the NV depth of 6--8~nm and $\approx 24$~nm closer than the effective distance of the tapping runs. The mid-lines of the ring pairs (Fig.~\ref{fig:contact}) give gradients that follow those of the tapping runs at the same $|B_\parallel|$ and continue up to $\approx 380~\mu\mathrm{T\,nm^{-1}}$ at 21~mT. In contact, the apex is closer to the NV and does not oscillate, which gives higher fields and gradients; tapping mode spares the tip, and its oscillation, synchronized with the pulse sequence as in Ref.~\cite{hong2012coherent}, could serve as an AC field source.

\paragraph{Magnetized length of the coating.} At 200--300~nm from the apex, a sizeable part of the field comes from the coating far up the cone. In the pseudo-pole model of thin-film tips~\cite{haberle2012}, the coating is magnetized along the axis over its full height, here 12~$\mu$m; with this height, the 2~mT rings lie up to 50~nm outside the measured ones on the side away from the apex. The calibration therefore includes the magnetized length $L = h_o$ and gives $L = 0.73~\mu$m. Table~\ref{tab:length} compares $L = 0.3$--$12~\mu$m with all other parameters fixed and the placement refitted. The low-field contours select $L$: at 0.5--2.5~mT, the median misfit is $+0.14$ and $-0.05$~mT for $L = 0.73~\mu$m, $+0.76$ to $+0.98$~mT for the full height and $-0.59$ to $-0.87$~mT for $0.3~\mu$m, whereas the contours above 13~mT stay within 1~nm for all $L \geq 0.6~\mu$m. Over all contours, the misfit is smallest for $L = 0.7$--$1~\mu$m (0.31--0.32~mT rms). These data are consistent with a coating that is not magnetized along the axis far from the apex, for example because of domains or a magnetization in the plane of the facets~\cite{thiaville1997measurement}; the calibration gives an effective magnetized length and does not resolve the magnetization pattern.

\begin{table}[!htbp]
    \centering
    \caption{Magnetized length $L$ of the coating (outer cone height), all other parameters of Table~\ref{tab:forward-fit} fixed, placement fitted to the contours of the single-drive run. Misfit: model transition of the measured branch minus frame frequency, divided by $\gamma_e$ (4000 random contour points). Median misfit for $|B_\parallel|$ = 0.5--1.5 / 1.5--2.5 / 6--9 / 9--13 / 13--19~mT; positive: model field too strong. 2~mT sector: largest median displacement (misfit divided by the model gradient) of the 1.5--2.5~mT contour points in eight $45^\circ$ sectors around the NV. $B_\perp$ ratio: predicted over measured $B_\perp$ of the double-drive run at 80--160$^\circ$ / 230--300$^\circ$ (mean of the medians in $40^\circ$ bins; placement: position and offset fitted).}
    \label{tab:length}
    \footnotesize
    \begin{tabular}{@{}lcccc@{}}
        \toprule
        $L$ ($\mu$m) & rms misfit (mT) & median misfit (mT) & 2~mT sector (nm) & $B_\perp$ ratio \\
        \midrule
        0.3 & 1.14 & $-0.59$ / $-0.87$ / $-1.29$ / $-0.72$ / $+0.49$ & $-103$ & 0.80 / 0.87 \\
        0.6 & 0.41 & $0.00$ / $-0.20$ / $-0.40$ / $-0.23$ / $+0.23$ & $+26$ & 0.83 / 0.92 \\
        0.73 (main text) & 0.32 & $+0.14$ / $-0.05$ / $-0.24$ / $-0.15$ / $+0.18$ & $+22$ & 0.83 / 0.92 \\
        1 & 0.31 & $+0.35$ / $+0.18$ / $-0.04$ / $-0.07$ / $+0.13$ & $-30$ & 0.84 / 0.93 \\
        2 & 0.48 & $+0.68$ / $+0.49$ / $+0.21$ / $+0.04$ / $+0.02$ & $-50$ & 0.85 / 0.94 \\
        4 & 0.59 & $+0.85$ / $+0.66$ / $+0.33$ / $+0.11$ / $-0.02$ & $-61$ & 0.86 / 0.95 \\
        12 & 0.67 & $+0.98$ / $+0.76$ / $+0.41$ / $+0.14$ / $-0.04$ & $-70$ & 0.86 / 0.95 \\
        \bottomrule
    \end{tabular}
\end{table}

\paragraph{Model frames.} The model frames of Fig.~4(a) of the main text are resonance maps of the calibrated tip. At each tip position, the transition frequencies for the local $B_\parallel$ and $B_\perp$ are weighted with a Lorentzian line of 10~MHz FWHM (the width of the $\pi$-pulse transfer function) and by the pulsed-ODMR dip that the NV gives in the local field, computed with the seven-level rate model and the room-temperature rates of Ref.~\cite{tetienneMagneticfielddependentPhotodynamicsSingle2012}. The dip has a zero-field contrast of 12\%, as measured on the outer rings (11--13\%), and falls to 0.37 of this value at $B_\perp = 10$~mT and to 0.10 at 20~mT. This weaker dip is most likely why the resolved arcs end where $B_\perp$ reaches 10--15~mT. The optical quenching by the coating is not included.

\section{Other tip models}
\label{sec:charge}

\paragraph{Other cone geometries.} The six frames do not fix the geometry of the tip (Sec.~\ref{sec:forward-fit}), and the magnetization found for a fixed geometry depends on it. We therefore fitted the coated cone with its hemispherical apex for 26 geometries within and around the specifications (Table~\ref{tab:geometry-scan}): coating thickness 10--23~nm, outer apex radius 15--24.5~nm and full opening angle 4--12$^\circ$, with the tilt and azimuths of Table~\ref{tab:forward-fit}. For each geometry, $\mu_0 M_s$, $L$, the apex height and the placement were fitted to 800 random contour points. All 26 cones fit the contours about equally well, with 0.26--0.32~mT rms, and reproduce the transverse field of the double drive with median ratios of 0.91--0.93. They place the apex 34--51~nm above the NV and need a magnetized length of 0.5--1.1~$\mu$m. Their magnetization, however, spans $\mu_0 M_s = 0.64$--2.40~T: a thinner coating, a sharper apex or a narrower cone is compensated by a larger magnetization, up to more than the 1.79~T of bulk Co. For the geometry of Table~\ref{tab:forward-fit}, the contours give 0.82~T, the apex 40~nm above the NV and $L = 0.66~\mu$m, close to the values of the six frames (0.76~T, 34~nm, $0.73~\mu$m). With the apex fixed 6--15~nm above the NV instead, 32 cones gave 0.53--1.98~T, with 0.38--0.70~mT rms and magnetized lengths of 0.6--12~$\mu$m.

\begin{table}[!htbp]
    \centering
    \caption{Coated cones of other geometries (tilt $28^\circ$, hemispherical apex), each fitted to the contours of the single-drive run with the apex height free. $d$: coating thickness; $r_a$: outer apex radius; $\alpha_c$: full opening angle; gap: fitted apex surface above the NV; $L$: fitted magnetized length; misfit: rms over 4000 contour points; $B_\perp$ ratio: median of predicted over measured $B_\perp$ at the 240 resolved rays of the double drive; bold: geometry of Table~\ref{tab:forward-fit}.}
    \label{tab:geometry-scan}
    \footnotesize
    \begin{tabular}{@{}rrrr|rrrr@{}}
        \toprule
        $d$ & $r_a$ & $\alpha_c$ & gap & $\mu_0 M_s$ & $L$ & misfit & $B_\perp$ \\
        (nm) & (nm) & ($^\circ$) & (nm) & (T) & ($\mu$m) & (mT) & ratio \\
        \midrule
        10 & 15 & 4 & 47 & 2.40 & 0.73 & 0.27 & 0.91 \\
        10 & 15 & 7 & 42 & 1.94 & 0.56 & 0.30 & 0.92 \\
        10 & 15 & 10 & 37 & 1.62 & 0.50 & 0.32 & 0.92 \\
        10 & 20 & 4 & 51 & 1.76 & 1.01 & 0.26 & 0.91 \\
        10 & 20 & 7 & 46 & 1.51 & 0.67 & 0.27 & 0.91 \\
        10 & 20 & 10 & 42 & 1.31 & 0.56 & 0.29 & 0.92 \\
        15 & 17 & 4 & 44 & 1.67 & 0.71 & 0.28 & 0.91 \\
        15 & 17 & 7 & 39 & 1.35 & 0.55 & 0.30 & 0.93 \\
        15 & 17 & 10 & 34 & 1.12 & 0.49 & 0.32 & 0.93 \\
        15 & 20 & 4 & 46 & 1.37 & 0.84 & 0.27 & 0.91 \\
        15 & 20 & 7 & 41 & 1.14 & 0.61 & 0.29 & 0.92 \\
        15 & 20 & 10 & 37 & 0.98 & 0.53 & 0.30 & 0.93 \\
        15 & 20 & 12 & 35 & 0.89 & 0.49 & 0.32 & 0.92 \\
        15 & 24 & 4 & 47 & 1.09 & 1.09 & 0.26 & 0.91 \\
        15 & 24 & 7 & 43 & 0.95 & 0.70 & 0.27 & 0.91 \\
        15 & 24 & 10 & 40 & 0.83 & 0.58 & 0.29 & 0.92 \\
        18.9 & 24.26 & 4 & 45 & 0.95 & 0.96 & 0.26 & 0.91 \\
        \textbf{18.9} & \textbf{24.26} & \textbf{6.93} & \textbf{40} & \textbf{0.82} & \textbf{0.66} & \textbf{0.28} & \textbf{0.91} \\
        18.9 & 24.26 & 10 & 36 & 0.71 & 0.55 & 0.29 & 0.92 \\
        18.9 & 24.26 & 12 & 34 & 0.66 & 0.51 & 0.31 & 0.93 \\
        19 & 21 & 4 & 44 & 1.16 & 0.79 & 0.27 & 0.91 \\
        19 & 21 & 7 & 39 & 0.96 & 0.58 & 0.29 & 0.92 \\
        19 & 21 & 10 & 35 & 0.82 & 0.51 & 0.31 & 0.93 \\
        23 & 24.5 & 4 & 43 & 0.88 & 0.85 & 0.27 & 0.91 \\
        23 & 24.5 & 7 & 38 & 0.74 & 0.61 & 0.28 & 0.92 \\
        23 & 24.5 & 10 & 34 & 0.64 & 0.52 & 0.30 & 0.93 \\
        \bottomrule
    \end{tabular}
\end{table}

\paragraph{Pseudo-pole model.} In the pseudo-pole model of thin-film MFM tips~\cite{haberle2012}, the magnetic charge of the coating forms a semi-infinite line along the tip axis, starting at the apex, with line density $\lambda$. Its field falls off as $1/R$; directly below the apex it is $p/z$, with $p = \mu_0\lambda/(4\pi)$. For a coating magnetized uniformly along the axis, $\lambda = M_s\,\mathrm{d}A/\mathrm{d}z$, where $\mathrm{d}A/\mathrm{d}z = 2\pi(r_a^{(o)}-r_a^{(i)})\tan(\alpha_c/2) = 7.2$~nm$^2$ per nm is the growth of the coating cross-section with height; the geometry of Table~\ref{tab:forward-fit} with $\mu_0 M_s = 0.76$~T gives $p = 0.43$~T\,nm. Fitted to the contours ($p$ and the start $h$ of the line free; vertical, as in Ref.~\cite{haberle2012}, or along the tilted tip axis), the line fits only to 1.2~mT rms (Table~\ref{tab:linemodels}). Its field is about 1~mT too strong at 0.5--4.5~mT and 0.7--0.9~mT too weak above 12.5~mT, and its 2~mT rings lie up to 270--490~nm off. The start of the line goes to the lower bound of 2~nm above the NV, with $p = 0.69$--0.76~T\,nm, 1.6--1.75 times the value of the geometry: the field of a line of charge alone decays too slowly away from the apex and is too weak close to it.

\begin{table}[!htbp]
    \centering
    \caption{Line-charge models of the tip fitted to the contours of the single-drive run, with the misfit and placement of Sec.~\ref{sec:prediction}: rms over 4000 points, median misfit for $|B_\parallel|$ = 0.5--2.5 / 2.5--4.5 / 4.5--8.5 / 8.5--12.5 / 12.5--20~mT (positive: model too strong), largest median displacement of the 2~mT contour points in eight $45^\circ$ sectors (as in Table~\ref{tab:length}) and the $B_\perp$ ratio of the double drive (as in Table~\ref{tab:geometry-scan}). $p = \mu_0\lambda/(4\pi)$; $h$: start of the line above the NV; $L$: length of the line, with the opposite charge at its end; $q_a$: point charge at the start of the line (apex face), in $10^{-9}$~A\,m. $^*$at the lower bound. Last row: coated cone of the main text, placement refitted.}
    \label{tab:linemodels}
    \footnotesize
    \begin{tabular}{@{}llccc@{}}
        \toprule
        Model & Parameters & rms (mT) & median misfit (mT) & \pcell{1.9cm}{2~mT sector (nm) / $B_\perp$ ratio} \\
        \midrule
        \pcell{2.7cm}{Pseudo-pole, vertical} & \pcell{3.9cm}{$p = 0.76$~T\,nm, $h = 2$~nm$^*$} & 1.19 & $+1.11$ / $+0.93$ / $+0.48$ / $-0.51$ / $-0.89$ & 266 / 1.03 \\
        \pcell{2.7cm}{Pseudo-pole, tilted} & \pcell{3.9cm}{$p = 0.69$~T\,nm, $h = 2$~nm$^*$} & 1.18 & $+1.12$ / $+0.90$ / $+0.41$ / $-0.42$ / $-0.67$ & 491 / 0.90 \\
        \pcell{2.7cm}{Line of length $L$} & \pcell{3.9cm}{$p = 1.10$~T\,nm, $h = 8$~nm, $L = 0.45~\mu$m} & 0.40 & $-0.09$ / $+0.01$ / $+0.13$ / $+0.08$ / $+0.01$ & 74 / 0.95 \\
        \pcell{2.7cm}{Line $+$ apex charge} & \pcell{3.9cm}{$p = 0.17$~T\,nm, $q_a = 1.52$, $h = 59$~nm, $L$ not determined} & 0.26 & $+0.05$ / $-0.02$ / $-0.05$ / $+0.01$ / $+0.10$ & 16 / 0.91 \\
        \pcell{2.7cm}{\quad $p$ of the geometry} & \pcell{3.9cm}{$p = 0.43$~T\,nm, $q_a = 1.19$, $h = 53$~nm, $L = 0.73~\mu$m} & 0.27 & $+0.04$ / $-0.00$ / $-0.01$ / $-0.02$ / $+0.09$ & -- \\
        \pcell{2.7cm}{\quad $p$ of the geometry, $L = 12~\mu$m} & \pcell{3.9cm}{$p = 0.43$~T\,nm, $q_a = 0.83$, $h = 27$~nm} & 0.49 & $+0.56$ / $+0.35$ / $+0.01$ / $-0.23$ / $+0.08$ & -- \\
        \pcell{2.7cm}{Coated cone (main text)} & \pcell{3.9cm}{Table~\ref{tab:forward-fit}} & 0.32 & $-0.00$ / $-0.09$ / $-0.19$ / $-0.15$ / $+0.18$ & 22 / 0.89 \\
        \bottomrule
    \end{tabular}
\end{table}

\paragraph{Line with an apex charge.} The coated cone differs from the pseudo-pole in two ways: its apex face carries a charge, $M_s$ times the cross-section of the coating there ($q_a = 1.06\times10^{-9}$~A\,m for 0.76~T), and its magnetization ends after the magnetized length, where the opposite charge sits. A line of length $L$ without the apex charge fits to 0.40~mT, but only with its start 8~nm above the NV and 2.5 times the line density of the geometry. With the apex charge added, it fits to 0.26~mT rms, with all band medians within 0.1~mT. With $p$ fixed at the value of the geometry, the fit gives $L = 0.73~\mu$m and $q_a = 1.19\times10^{-9}$~A\,m (1.1 times the apex face); extended to the full 12~$\mu$m of the coating, the line misfits twice as much and is 0.35--0.56~mT too strong below 4.5~mT. The pseudo-pole model therefore describes the tip once the apex face and the end of the magnetization are added, and with the line density of the coating geometry it gives the same magnetized length as the cone.

\paragraph{Transverse field without a tilt.} The vertical pseudo-pole has no tilt and misses the contours, yet it reproduces the asymmetry of the transverse field (Fig.~3(d) of the main text). Placed on the ring mid-lines of the double drive like the cone, its $B_\perp$ agrees with the measured one at the 240 resolved rays with a median ratio of 1.03 and an rms difference of 1.8~mT, compared with 0.90 and 2.1~mT for the tip of the main text. Along every contour, its $B_\perp$ is smallest at $\varphi = -7$ to $+2^\circ$, inside the sector where the ring pairs merge. The field of a source on the tip axis is parallel to the NV axis where the source lies on the extension of the NV axis and increasingly inclined away from this direction. The asymmetry of $B_\perp$ is therefore set mainly by the direction of the NV axis and constrains the tilt of the tip only weakly.

\section{Setup, sample and probe}
\label{sec:setup}

\paragraph{Setup.}
The experiments combine a home-built confocal microscope with a commercial atomic force microscope (JPK NanoWizard~3, Bruker Nano GmbH) on a modified stage that gives optical access from below and scanning-probe access from above (Fig.~1(a) of the main text). The NV centers lie close to the surface of a diamond solid immersion lens (SIL), which increases the photon collection efficiency by a factor of $\sim4.4$~\cite{siyushev2010}. A commercial magnetic-coated tip is scanned above the NV while the confocal spot stays on it, and a 20~$\mu$m copper wire across the diamond delivers the microwave (MW) field.

The NV is initialized and read out with $3~\mu$s pulses of a 532~nm continuous-wave laser (Laser Quantum Gem532), gated by an acousto-optic modulator (Crystal Technology 3200-146). An arbitrary waveform generator (Tektronix AWG70000A) generates the laser gates and the MW waveforms, which are amplified (Amplifier Research 60S1G4 and 75A400) before reaching the wire. The photoluminescence (PL) is detected with a single-photon counting module (Excelitas SPCM-AQRH-4X-TR), whose pulses are time-tagged by a multi-event time digitizer (FAST ComTec MCS6A, 200~ps resolution). The experiment is controlled with Qudi~\cite{binder2017qudi}.

\paragraph{Diamond sample.}
The sample is a 2~mm diameter hemispherical SIL of natural-abundance diamond, on which an isotopically purified (99.999\% $^{12}$C) layer of $\approx100$~nm was grown by plasma-enhanced chemical vapor deposition~\cite{findler2020}. Shallow NV centers were created by implantation of $^{15}$N$^{+}$ ions at 2--5~keV and annealing at 1000~$^\circ$C for 3~h in ultra-high vacuum. Before the measurements, the sample was cleaned in a boiling mixture of sulfuric, perchloric and nitric acid, which removes graphitic residues and leaves an oxygen-terminated surface.

\paragraph{Magnetic probe.}
The spatially resolved ODMR series was recorded with a Team Nanotec HR-MFM probe (HR-MFM 225C3.0-ML1-R). According to the supplier, its silicon cantilever is $225\pm15~\mu$m long and $35\pm3~\mu$m wide, with a nominal spring constant of $3.0$~N/m and a nominal resonance frequency of $75$~kHz (drive frequency $78.8$~kHz). The tip is higher than $9~\mu$m, with an uncoated radius below $10$~nm and a full cone angle below $10^\circ$. A Co-alloy hard magnetic coating (ML1) on the tip side, $20$~nm thick ($15$--$25$~nm, measured on a flat surface), gives an apex radius of $15$~nm ($<25$~nm guaranteed).

\paragraph{Tapping amplitude.}
The amplitude setpoint is given in volts of the deflection signal, and the deflection sensitivity $s$ of the March cantilever was not calibrated. A second HR-MFM cantilever of the same type, calibrated in the same AFM head from its thermal noise, gave $s = 46$--$56$~nm/V, so the March setpoints of $0.070$ and $0.071$~V correspond to $3.2$--$4.0$~nm. The contact-mode series points to a higher sensitivity for the March cantilever, $s \approx 76$~nm/V, and an amplitude of $5.4$~nm. We therefore take $A \approx 4$~nm ($3$--$5$~nm). The tip touches the surface at the lower turning point, so the apex is on average a few nanometers above the surface; this mean height is part of the apex height $z_0$ fitted by the models.

\section{Synchronization with the AFM scan}
\label{sec:sync}

\begin{figure}[!htbp]
    \centering
    \includegraphics[width=\linewidth]{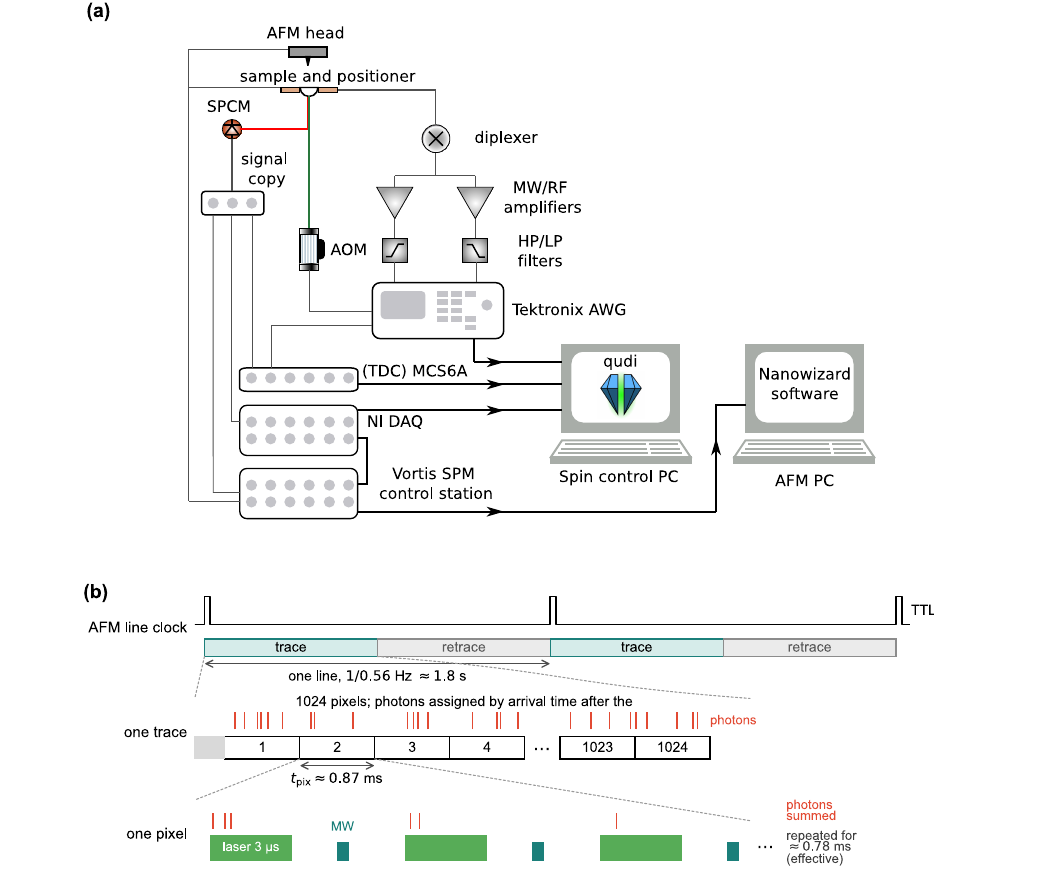}
    \caption{Synchronization of the pulse sequences with the AFM scan. (a)~Wiring. The AWG gates the laser through the acousto-optic modulator (AOM) and generates the MW pulses, which pass filters and amplifiers before reaching the sample. The photon-counter (SPCM) signal is copied to the time digitizer (MCS6A), a data-acquisition card (DAQ) and the AFM controller. Qudi on the spin-control PC runs the AWG, the MCS6A and the DAQ; the NanoWizard software on the AFM PC runs the scan. (b)~Timing (schematic, not to scale). The AFM line clock (TTL, one pulse per scan line) is the master; the photons time-tagged by the MCS6A are binned into the $1024$ pixels of each line by their arrival time after the TTL pulse. Within one pixel, the AWG repeats the pulse sequence continuously; the $3~\mu$s laser pulse reads out one repetition and initializes the next, and the photons of all readout windows are summed.}
    \label{fig:sync}
\end{figure}

The AFM moves the tip line by line over the NV while the confocal spot stays fixed (Fig.~\ref{fig:sync}). The master clock is the AFM line clock. At the start of every scan line, the AFM controller sends a TTL pulse, and the photons time-tagged during the line are assigned to its pixels by their arrival time after this pulse. A copy of the photon-counter signal goes to the AFM controller (Vortis SPM Control Station) for real-time monitoring, while Qudi runs the AWG and the time digitizer.

During one pixel, the AWG repeats the pulse sequence (laser initialization and readout, MW $\pi$ pulse) continuously, and the photons of all readout windows are summed into one image value. With $1024$ pixels per line, a line rate of $0.5$~Hz and trace plus retrace, a pixel lasts $t_{\mathrm{pix}} \approx 0.87$~ms. In tapping mode the tip oscillates during every sequence. A trigger starts the AFM scan and the pulse sequence together, and the line clock marks every line. No trigger is derived from the cantilever oscillation, so each repetition samples a random phase of it and the frame shows the field averaged over the oscillation.

A frame of $1024$ lines takes $1024 \times 2.07~\mathrm{s} = 35$~min, of which $1024^2 \times 0.87~\mathrm{ms} = 15$~min collect photons. The 42 frames of the series were saved every 35~min~16~s, with one additional pause of 5~min, and took $24.7$~h in total, so that the two transitions of a contour were recorded up to 19~h apart. The MW frequency was stepped upward from frame to frame, from $2300$ to $3468.5$~MHz.

\section{Contours and gradient}
\label{sec:contours}

\paragraph{Background correction.}\label{sec:background} The 42 pulsed-ODMR frames ($1\times1~\mu\mathrm{m}^2$, $1024\times1024$ pixels, line rate $0.5$~Hz, duty cycle $0.89$, tapping mode at $78.8$~kHz) were converted to count rates $I_k(x,y)$. From each frame, the mean frame of the run, $B = N^{-1}\sum_k I_k$, smoothed with a Gaussian kernel of $\sigma = 10$~pixels ($9.8$~nm), was subtracted together with the difference in mean count rate,
\begin{equation}
    I_k^{\mathrm{corr}}(x,y) = I_k(x,y) - \big(\mathcal{G}_\sigma * B\big)(x,y) - \big(\bar{I}_k - \bar{B}\big),
    \label{eq:background-corrected}
\end{equation}
with $\bar{I}_k$ and $\bar{B}$ the means over the frame. The smoothing keeps the rings out of the subtracted background. It also blurs the edge of the quenched spot, so a residual of this edge remains in the corrected frames; center-line points in the strongly quenched area are therefore discarded (Ring center lines, below). The correction removes the MW-independent fluorescence, including its quenching by the probe: optically, through non-radiative energy transfer into the metal~\cite{chanceMolecularFluorescenceEnergy1978,angerEnhancementQuenchingSingleMolecule2006,novotnyPrinciplesNanoOptics2012,schellScanningSingleQuantum2014,beamsNanoscaleFluorescenceLifetime2013}, and magnetically, where the tip field has a large component perpendicular to the NV axis~\cite{tetienneMagneticfielddependentPhotodynamicsSingle2012,rondinMagnetometryNitrogenvacancyDefects2014}. The quenched spot marks the tip positions above the NV.

\paragraph{Ring center lines.} In every frame, the dark rings were enhanced with a difference-of-Gaussians band-pass filter ($\sigma = 1.5$ and $15$~pixels), thresholded at three times the robust noise level of the filtered image, cleaned (morphological opening, connected regions of at least 150 pixels) and reduced to one-pixel-wide center lines. Center-line pixels where the MW-independent fluorescence of the mean frame is quenched by more than $30\%$ were discarded: there the skeleton follows the edge of the quenched area, whereas only $0.9\%$ of the ring points lie this deep in the quench. Each center line was assigned the field $|B_\parallel| = |f - D|/\gamma_e$ with $D = 2870$~MHz and $\gamma_e = 28$~MHz\,mT$^{-1}$. Frames at $D \pm n \times 28.5$~MHz give the same contour level $n$; the center lines of the two transitions are kept as separate sets. Contours were found up to $n = 16$ ($16.3$~mT). At higher fields the oscillation of the tapping tip smears the rings: for $A = 4$~nm (Sec.~\ref{sec:setup}) the field at the NV changes by 1.5--2.2~mT over one oscillation at 17--20~mT, more than the 1.02~mT between neighboring contours. In contact mode, without the oscillation, the ring pairs are resolved up to 25~mT (Sec.~\ref{sec:prediction}, Fig.~\ref{fig:contact}).

\paragraph{Drift.} The tip drifted by up to $\approx 20$~nm from its mean position during the 25~h run. The drift of every frame was measured by registering the MW-independent fluorescence background, the dark disk where the tip sits in the optical spot, and every center line was shifted back by it. Because the frequency was stepped upward, the two frames of level $n$ were recorded $2n \times 35$~min apart, up to $18.8$~h for $n = 16$. Before registration, the later $f>D$ ring lies inside the earlier $f<D$ ring above 9~mT by a median of 15--29~nm; after registration, by 2~nm. At 3--8~mT, the remaining 4--14~nm have the sign expected from the transverse field (Sec.~\ref{sec:doubledrive}).

\paragraph{Local gradient.} For every pixel of contour $n$, the distances $d_{n\pm1}$ to the nearest pixels of the neighboring contours \emph{of the same transition} were taken within 60~nm. The contour spacing is $(d_{n+1} + d_{n-1})/2$ when both neighbors are found and the single distance otherwise, and the local gradient is $G = 1.018~\mathrm{mT}/\text{spacing}$. Spacings below two pixels ($1.95$~nm), where neighboring rings are not resolved, were discarded. Merging the center lines of both transitions would mix their offset into the spacing and overestimate the gradient at 4--8~mT by up to 60\%. Table~\ref{tab:odmr-gradient} lists the median gradient for each contour level.

\paragraph{Ring profiles and resolution.} For each frame, the background-corrected PL was averaged as a function of the distance from the ring center line, using only pixels closer to this contour than to its neighbors. The full half-profile is available only for the outer contours (1--5~mT). There, the rings are $13\%$ deep and, from the slope of a Lorentzian dip, $|\mathrm{d}I/\mathrm{d}x|_{\max} = \tfrac{9}{4\sqrt3}\,\text{depth}/\text{FWHM}$, about $10$~nm wide. With the local gradient, this width corresponds to $\Gamma = \gamma_e G \cdot \text{FWHM} \approx 4$--$10$~MHz (median 7~MHz), within the width of the $\pi$-pulse transfer function, $1.6\,\Omega \approx 9.6$~MHz for $\Omega/2\pi \approx 6$~MHz. The pixel noise divided by the steepest slope of the profile gives the localization precision $\delta x$, and $\delta B = \delta x\,G$ gives the field resolution per pixel. It is $70$--$140~\mu$T on the outer contours and $240$--$770~\mu$T on the inner ones, where the rings overlap (shot noise, median $132~\mu$T). The measured pixel noise ($27.8$~kcounts\,s$^{-1}$) is $16\%$ above the shot noise of 496~kcounts\,s$^{-1}$ in $0.87$~ms.

\begin{table}[!htbp]
    \centering
    \caption{Local lateral gradient $G$ ($\mu\mathrm{T\,nm^{-1}}$) for each contour level, from the spacing to the neighboring contours of the same transition: median and interquartile range over all points of the contour, for the $f<D$ and $f>D$ frames of the single-drive run (registered to the drift, quench edge removed; the $f<D$ frame at 8.14~mT is left out, because its ring lies at the radius of the 9.16~mT ring) and for the double-drive run (mid-lines of the ring pairs, Sec.~\ref{sec:doubledrive}; levels below 4~mT not reliably detected). Bottom: medians per $|B_\parallel|$ band over all points.}
    \label{tab:odmr-gradient}
    \begin{tabular}{@{}rccc@{}}
        \toprule
        $|B_\parallel|$ (mT) & $f<D$ & $f>D$ & double drive \\
        \midrule
         1.02 & 27 (20--41) & 25 (20--32) & -- \\
         2.04 & 22 (18--27) & 21 (18--26) & -- \\
         3.05 & 27 (23--36) & 28 (23--39) & -- \\
         4.07 & 38 (34--46) & 39 (34--52) & 41 (38--63) \\
         5.09 & 55 (50--64) & 55 (47--74) & 50 (43--70) \\
         6.11 & 73 (64--93) & 73 (64--96) & 67 (53--120) \\
         7.12 & 92 (75--130) & 89 (84--104) & 84 (65--140) \\
         8.14 & -- & 121 (100--154) & 78 (68--117) \\
         9.16 & 136 (113--157) & 126 (115--142) & 115 (107--159) \\
        10.18 & 144 (137--155) & 142 (133--153) & 177 (140--334) \\
        11.20 & 166 (155--178) & 167 (157--178) & 207 (152--261) \\
        12.21 & 186 (150--242) & 174 (162--192) & 167 (143--195) \\
        13.23 & 209 (192--293) & 207 (197--243) & 204 (160--243) \\
        14.25 & 264 (238--295) & 197 (185--215) & 154 (142--188) \\
        15.27 & 230 (216--288) & 219 (201--254) & 232 (199--271) \\
        \midrule
        1--4 mT band & 24 & 24 & -- \\
        4--8 mT band & 61 & 63 & 61 \\
        8--12 mT band & 150 & 139 & 132 \\
        12--17 mT band & 221 & 203 & 198 \\
        \bottomrule
    \end{tabular}
\end{table}

\paragraph{Uncertainty budget.}\label{sec:uncertainty} Table~\ref{tab:budget} lists the contributions to the uncertainty of the contours and the gradient.

\begin{table}[!htbp]
    \centering
    \caption{Contributions to the uncertainty of the field map and the gradient.}
    \label{tab:budget}
    \footnotesize
    \begin{tabular}{@{}lll@{}}
        \toprule
        Source & Affects & Size \\
        \midrule
        \pcell{3.6cm}{$\gamma_e$ (28.0 used, 28.03~GHz\,T$^{-1}$)} & \pcell{3.6cm}{scale of all contour values} & \pcell{6.6cm}{$-0.1\%$} \\
        \pcell{3.6cm}{$D$ assumed 2870.0~MHz} & \pcell{3.6cm}{contour values} & \pcell{6.6cm}{$0.036$~mT per MHz of error, opposite for the two transitions, cancels in their mean; $D$ shifts by $-74$~kHz\,K$^{-1}$} \\
        \pcell{3.6cm}{Transverse field} & \pcell{3.6cm}{contour values near the apex} & \pcell{6.6cm}{$\delta_\perp = 3\gamma_e B_\perp^2/2D$: 0.03, 0.37, 1.5~mT at $B_\perp$ = 2, 5, 10~mT; opposite for the two transitions; measured by the double drive} \\
        \pcell{3.6cm}{$^{15}$N hyperfine (3.0~MHz)} & \pcell{3.6cm}{ring position} & \pcell{6.6cm}{symmetric doublet within the $\pi$-pulse width; no shift} \\
        \pcell{3.6cm}{Ring localization} & \pcell{3.6cm}{gradient per point} & \pcell{6.6cm}{1--5~nm per pixel (shot noise); averaged along each contour} \\
        \pcell{3.6cm}{Scanner calibration (lateral)} & \pcell{3.6cm}{gradient ($\propto 1/\text{length}$)} & \pcell{6.6cm}{not verified in this work} \\
        \pcell{3.6cm}{Tip drift during a run} & \pcell{3.6cm}{single-drive contours} & \pcell{6.6cm}{up to $\approx 20$~nm, measured; gradients change by $\leq 10\%$ when registered; none within a double-drive frame} \\
        \pcell{3.6cm}{Repeatability} & \pcell{3.6cm}{gradient} & \pcell{6.6cm}{band medians of three ring sets within 6--13\%} \\
        \pcell{3.6cm}{Tapping motion} & \pcell{3.6cm}{field averaged over the oscillation} & \pcell{6.6cm}{amplitude $\approx 4$~nm (3--5~nm, Sec.~\ref{sec:setup}); the mean apex height is part of the fitted $z_0$} \\
        \pcell{3.6cm}{Resolution limit} & \pcell{3.6cm}{largest resolvable gradient} & \pcell{6.6cm}{contours closer than 2 pixels: $G \gtrsim 0.5~\mathrm{mT\,nm^{-1}}$ not resolved} \\
        \bottomrule
    \end{tabular}
\end{table}

\section{Double drive and transverse field}
\label{sec:doubledrive}

\paragraph{Data.} The double-drive series was recorded with the same NV center and tip three days after the single-drive run, in tapping mode ($78.8$~kHz, amplitude setpoint $0.071$~V against $0.070$~V in the single-drive run), over $1\times1~\mu\mathrm{m}^2$ with $1024\times1024$ pixels and a line rate of $0.5$~Hz (34~min per frame, 21 frames, 12~h). The laser and both tones were on continuously (CW two-tone ODMR). The AWG synthesized the two tones together, with equal amplitudes (Rabi frequency $\approx 9$~MHz for one tone alone) and phases of $0^\circ$ and $90^\circ$. Frame $k = 0,\dots,20$ applies $2300 + 28.5\,k$ and $3440 - 28.5\,k$~MHz, i.e.\ $D \mp n\Delta f$ with $n = 20-k$, the frequency grid of the single-drive run. The frequencies are not stored in the AFM files; they follow from the measurement script and the frame labels, $B = (f_2 - f_1)/2\gamma_e$.

\paragraph{Origin of the ring pairs.} The single-drive frames at the same levels and with the same tapping settings show one ring each (Fig.~3(b) of the main text), so the splitting into two rings comes from the two transitions and not from the tip motion. With $H = D S_z^2 + \gamma_e(B_\parallel S_z + B_\perp S_x)$, a transverse field shifts both transitions upward, to second order by $\delta_\perp = 3\gamma_e B_\perp^2/(2D)$ in field units. The $f_-$ resonance of level $n$ then lies at $|B_\parallel| = n\Delta f/\gamma_e + \delta_\perp$ (inner ring) and the $f_+$ resonance at $n\Delta f/\gamma_e - \delta_\perp$ (outer ring). An error $\delta D$ in the zero-field splitting gives a constant difference $2\,\delta D/\gamma_e \approx 0.07$~mT per MHz, whereas the measured difference varies from zero to $\approx 3$~mT along a single ring. The $^{15}$N hyperfine doublet (3~MHz) lies within the $\pi$-pulse linewidth and shifts both transitions symmetrically.

\paragraph{Ring detection.} Each frame was band-pass filtered (difference of Gaussians, $\sigma = 1.2$ and 8 pixels). The field maximum was located by fitting circles to the ring pixels of the high-field frames $k = 3$--7 (spread of the centers $\pm4$~pixels), and every frame was resampled on polar coordinates around it ($1^\circ$, $0.5$~pixel). The darkest smooth closed path, found by dynamic programming with at most two pixels of radial change per degree, gives the main ring. The partner ring is a second dip along the same ray, deeper than four times the noise, $3$--$45$~pixels away and continuous with its neighbors (deviation from a running median over $9^\circ$ below 2~pixels). Pairs closer than $\approx 2.9$~nm are not separated.

\paragraph{Transverse field.} Along each ray, the ring separation $s$ is converted into a field difference with the mean spacing $a$ of the levels along the same ray, half the distance between the mid-lines of the levels $n\pm1$, $\Delta B = (\Delta f/\gamma_e)\,s/a$; no gradient from another measurement enters. $B_\perp$ follows from the exact eigenvalues of $H$: for each level, the field difference between the $f_-$ and $f_+$ resonances was tabulated as a function of $B_\perp$ (0--30~mT) and inverted; at $|B_\parallel| = 6.1$~mT and $B_\perp = 8$~mT, the exact and the second-order difference agree within $0.2\%$. Errors of $\pm1$~nm in each ring position ($\pm1.4$~nm in $s$) give the bars of Fig.~3(d) of the main text (Table~\ref{tab:bperp}). Where the rings merge, $s < 2.9$~nm gives the upper limit $B_\perp \lesssim 2.9$~mT (median over the rays). On the innermost double-drive contour (17.3~mT), the 18.3~mT ring is missing on most rays, so $a$ is taken from the spacing to the 16.3~mT contour alone. The rings merge there from $\varphi = -63$ to $+36^\circ$ (70 rays), and $s < 2.9$~nm gives $B_\perp \lesssim 4.1$~mT, i.e., a field within $13^\circ$ of the NV axis. In the tip model (Sec.~\ref{sec:prediction}), the field is parallel to the NV axis 34~nm from the center of the rings along the in-plane direction of the NV axis, at $|B_\parallel| = 17.7$~mT, inside the last resolved contour; the rings merge where the contours pass closest to this position.

\begin{table}[!htbp]
    \centering
    \caption{Transverse field from the double-drive ring pairs. Rays: number of rays ($1^\circ$) with a resolved pair; $s$: median ring separation; $B_\perp$: median and 10--90\% range over these rays. Where the rings merge (azimuth $\varphi = -51$ to $+45^\circ$ from the in-plane projection of the NV axis, Fig.~3(d) of the main text), $B_\perp \lesssim 2.9$~mT.}
    \label{tab:bperp}
    \begin{tabular}{@{}cccc@{}}
        \toprule
        $|B_\parallel|$ (mT) & rays & $s$ (nm) & $B_\perp$ (mT) \\
        \midrule
        5.09 & 83 & 13.2 & 5.0 (3.1--8.3) \\
        6.11 & 52 & 10.7 & 5.1 (3.6--11.4) \\
        7.12 & 47 & 11.7 & 6.8 (3.7--13.2) \\
        8.14 & 29 & 7.8 & 6.2 (4.8--12.0) \\
        9.16 & 24 & 11.0 & 7.9 (4.6--10.6) \\
        10.18 & 5 & 7.3 & 6.5 (6.0--8.6) \\
        \bottomrule
    \end{tabular}
\end{table}

\paragraph{Gradient from the double drive.} The mid-lines of the ring pairs (mean radius of the inner and outer ring along each ray) give the contour of $|B_\parallel|$ free of the transverse shift, and their spacing gives the gradient (Table~\ref{tab:odmr-gradient}). Because both transitions are recorded in the same frame, these contours carry no offset between the transitions, and they need half the frames of the single-drive series for the same levels.

\section{Resonance rings with other NV centers and tips}
\label{sec:other-nvs}

\begin{figure}[!htbp]
    \centering
    \includegraphics[width=0.72\linewidth]{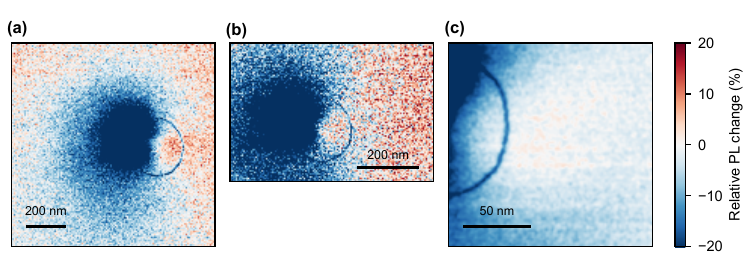}
    \caption{Resonance rings with other NV centers of the same diamond: single frames in contact mode with CW ODMR, recorded with other tips than in the main text. Color: relative PL change from the unquenched level, without background subtraction, smoothed over $\approx 1$~nm; blue: darker. The dark disk is the quenching by the tip. (a)~NV center 5.8~nm deep, at 2600~MHz ($|B_\parallel| = 9.6$~mT). (b,~c)~NV center 7--8~nm deep, at 2500~MHz (13.2~mT; frame stopped part way) and at 2300~MHz (20.4~mT; 150~nm zoom).}
    \label{fig:other-nvs}
\end{figure}

Rings of constant $|B_\parallel|$ also appear with other NV centers of the same diamond (Fig.~\ref{fig:other-nvs}). Two of them, 5.8 and 7--8~nm deep (depths measured with the NMR signal of surface protons, Appendix~A of the main text), were scanned in contact mode with other magnetic tips, with CW ODMR at a fixed MW frequency. The deeper one shows a ring at 20.4~mT, above the contours of the main text (up to 17.3~mT). These are single frames from earlier sessions and are not used in the analysis.

\section{Comparison with previous work}
\label{sec:literature}

Table~\ref{tab:literature} lists earlier experiments with a magnetic field gradient at an NV center, with the values reported in each work. The two earlier NV maps of commercial MFM tips differ from the contours as follows. The multi-fringe images of Ref.~\cite{haberle2013high} recorded several contours in one scan with an optimal-control pulse, over $\pm 0.8$~mT around a 7.8~mT bias field; the apex lay outside the bandwidth of the pulse, and the authors proposed to obtain the gradient from a second, shifted image. Each ODMR frame carries one known value without a bias field, and the spacing of the contours of neighboring frames gives the gradient directly, up to 16~mT at the field maximum. The point-by-point map of Ref.~\cite{sakarQuantumCalibratedMagnetic2021} recorded a full ODMR spectrum on a 100~nm grid. It gave the full field vector at the tip center and its dependence on the tip height. The ODMR frames resolve the field near the apex at nanometer spacing and, with the double drive, its transverse component along the rings. The calibrated model predicts the full vector at every tip position, including the center, where the frames are quenched (Sec.~\ref{sec:prediction}). Because the contours depend little on the apex height (Sec.~\ref{sec:forward-fit}), the calibration does not require the depth of the NV center. Scanning gradiometry with a mechanically oscillated NV probe~\cite{huxter2022} converts the weak gradients of a sample into ac signals and reaches $\approx 100$~nT\,Hz$^{-1/2}$ for nanotesla fields; the contours address the opposite regime, millitesla fields and gradients four orders of magnitude larger, without oscillation or lock-in detection.

\begin{table}[H]
    \centering
    \caption{Experiments with a magnetic field gradient at an NV center, as reported in each work. $G$: largest field gradient reported. Position: res.\ = resolution (width of a resonance); prec.\ = localization precision. --: not reported.}
    \label{tab:literature}
    \begin{tabular}{@{}llcl@{}}
        \toprule
        Ref. & Setup & $G$ (mT\,nm$^{-1}$) & Position \\
        \midrule
        \cite{balasubramanianNanoscaleImagingMagnetometry2008} & \pcell{10.6cm}{NVs in nanodiamonds, applied gradient} & -- & 5~nm res. \\
        \cite{grinolds2011quantum} & \pcell{10.6cm}{custom magnetic tip over bulk NVs} & 0.1 & 0.2~nm prec. \\
        \cite{hong2012coherent} & \pcell{10.6cm}{oscillating custom tip, synchronized echo} & 0.018 & -- \\
        \cite{haberle2013high} & \pcell{10.6cm}{commercial MFM tip, optimal-control pulse, several contours per scan} & -- & -- \\
        \cite{grinoldsSubnanometreResolutionThreedimensional2014} & \pcell{10.6cm}{custom magnetic tip, dark spins} & 0.24 ($\geq 1.2$) & 0.8~nm res. \\
        \cite{araiFourierMagneticImaging2015} & \pcell{10.6cm}{microcoil gradients, k-space imaging} & -- & $<5$~nm res. \\
        \cite{sakarQuantumCalibratedMagnetic2021} & \pcell{10.6cm}{commercial MFM tip, ODMR spectrum per point, 100~nm grid} & -- & -- \\
        \cite{huxter2022} & \pcell{10.6cm}{oscillating NV probe over a sample, ac detection of nT fields} & -- & -- \\
        \midrule
        \textbf{This work} & \pcell{10.6cm}{commercial MFM tip, 2D pulsed ODMR, 1~nm pixels, double drive} & 0.2 & \pcell{2.6cm}{\raggedright 1--5~nm prec.\ per pixel, $<1$~nm above 10~mT} \\
        \bottomrule
    \end{tabular}
\end{table}

\bibliographystyle{apsrev4-2}
\bibliography{references}